\documentclass[preprint,12pt,authoryear,nopreprintline]{elsarticle}
\usepackage[utf8]{inputenc}
\usepackage[T1]{fontenc}
\usepackage{lmodern}
\usepackage{microtype}
\usepackage{amsmath,amssymb,amsthm}
\usepackage{booktabs}
\usepackage{array}
\usepackage{graphicx}
\usepackage{xcolor}
\usepackage{enumitem}
\usepackage{adjustbox}
\usepackage[section]{placeins}
\usepackage[colorlinks=true,linkcolor=blue!60!black,citecolor=blue!60!black,urlcolor=blue!60!black]{hyperref}

\newtheorem{theorem}{Theorem}
\newtheorem{proposition}{Proposition}
\newtheorem{corollary}{Corollary}
\newtheorem{lemma}{Lemma}
\theoremstyle{definition}
\newtheorem{definition}{Definition}
\newtheorem{numresult}{Numerical result}
\theoremstyle{remark}
\newtheorem*{remark}{Remark}

\newcommand{\lam}{\lambda}
\DeclareMathOperator{\logit}{logit}
\setlist{itemsep=1pt,topsep=3pt}
\graphicspath{{figures/}}
\journal{Games and Economic Behavior}

\begin{document}

\begin{frontmatter}

\title{Derived or Recalled? Identifying How LLM Agents Play Familiar Games, with Implications
for Mechanism Design}

\author{Meet Mehta\corref{cor1}}
\cortext[cor1]{ORCID: 0009-0000-3256-1337.}
\address{Independent researcher, Pune, India}

\begin{abstract}
Large language models (LLMs) increasingly act in strategic settings, and designing rules for them
requires knowing how they reach their choices. A model can play a textbook equilibrium by deriving
it from the rules or by recognising a famous game and recalling its answer. We model each answer
as retrieved with probability $\rho$ and derived otherwise. Isomorphic twins keep a game's
numbers, rules and information but remove its familiar wording, so any difference in play rejects
pure derivation. Traps change one rule so that the textbook answer is wrong; the textbook share
then bounds $\rho$ from above and, with a twin, from below. In five pre-registered studies, five
LLMs answer 22{,}244 questions about a second-price auction, a Cournot duopoly, a finitely
repeated prisoner's dilemma and a public goods game, each with a same-wording competence check.
Retrieval differs by model. Two models solve a Cournot game they no longer recognise, with
retrieval shares of at most 0.07 in every trap. A third has shares of 0.19--0.41 in the standard
wording, and a fourth loses the equilibrium once the familiar vocabulary goes. In the prisoner's
dilemma, the familiar wording draws play towards cooperation. Logit quantal response equilibrium
(QRE) fails pre-registered calibration for every model. We derive a closed-form cooperation
subsidy for QRE agents and a ceiling on quantal cooperation. In a pre-registered test, the subsidy
derived from fitted QRE reaches its target but overpays by up to twenty times: a fitted
behavioural model misleads the designer in a predictable direction.
\end{abstract}

\begin{keyword}
Large language models \sep Strategic reasoning \sep Quantal response equilibrium \sep Mechanism
design \sep Partial identification \sep Framing \sep Pre-registration
\JEL C45 \sep C72 \sep C91 \sep D44 \sep D82 \sep D91
\end{keyword}

\end{frontmatter}

\section{Introduction}

LLM agents are beginning to act in settings that game theory was built to analyse: bidding in
auctions, setting prices, negotiating, and drawing on shared resources. The rules of such
settings are designed, and designing them, which is the business of mechanism design, requires a
model of how participants behave. Classical mechanism design assumes rational players who
best-respond. Behavioural mechanism design replaces them with an empirically fitted model, most
prominently the logit quantal response equilibrium (QRE) \citep{mckelvey1995qre,goeree2016qre},
in which players choose better actions more often than worse ones, with a precision $\lam$.

Before a fitted model of LLM play can be trusted to design anything, a prior question must be
settled: \emph{is the play we measure reasoning about the rules in front of the model, or
retrieval of answers to famous problems?} The concern is concrete. The Vickrey auction, the
Cournot duopoly, the prisoner's dilemma and the public goods game are among the most
written-about games in any corpus a model is trained on. ``Bid your true value'',
``produce $(a-c)/3b$'' and ``defect in the last round'' appear thousands of times. LLM accuracy is
known to depend on how familiar a task looks, not only on what it requires
\citep{mccoy2024embers}. A mechanism tuned to recalled play may fail precisely when the designer
changes the rules, which is the only reason to design a mechanism at all.

\paragraph{Why this is a game-theoretic question} Whether players reason from the rules or rely
on familiar labels is a long-standing question about human strategic thinking. Models of bounded
depth of reasoning \citep{stahl1995,nagel1995,camerer2004,crawford2013} describe how far people
reason, and the name of a game alone changes how people play it \citep{liberman2004name}. LLM
agents sharpen the question and make it testable. Their training data contain the textbook
solutions of famous games, and an experimenter can vary how familiar a game looks while holding
its payoffs, rules and information exactly fixed. The answer also matters for design. A rule
calibrated to recalled play can fail exactly when the designer changes the rules, and a
behavioural model fitted to such play can mislead the designer in a predictable direction. We
show both.

\paragraph{Approach} We hold each game fixed and vary only its \emph{wording}, with five
devices. The first is the \emph{isomorphic twin}. The \emph{disguised} wording preserves every
number, rule and information structure, and removes the game's vocabulary. An \emph{extreme}
disguise (Stage~2C) removes the story too, codes the answer (for example, ``your offer is
$3x+5$'') and replaces the answer box. Section~\ref{sec:framework} shows that a purely deriving
agent's play is invariant to such relabelling, so any wording effect rejects pure derivation. The
second is the \emph{trap}: one rule changes so that the textbook answer becomes wrong (for
example, the winner pays twice the second bid). Traps are counterfactual tasks in the sense of
\citet{wu2024}, built so that recall and derivation give different answers, and
Section~\ref{sec:traps-theory} shows that they bound the share of retrieved answers.

The other three devices guard the measurement. A \emph{competence probe}, a short calculation in
the same wording, follows every answer, and only answers whose probe is passed are analysed, so a
wording effect cannot be a reading failure. \emph{Recognition is measured}: a validated code
records whether the explanation the model writes with its answer names the game (agreement with
blind hand coding: $\kappa=1.00$ on 60 answers, and 40 of 40 in the extreme wording), and
recognition and play are then read jointly, by rules fixed before the data. Finally, the studies
are \emph{pre-registered}: four OSF registrations and an addendum filed on OSF fix the
predictions, sample sizes, exclusions and tests before each study \citep{nosek2018prereg}, and
the analysis code was locked by cryptographic fingerprint.

\paragraph{Contributions and findings}
\begin{enumerate}
\item \textbf{Identification.} We model each answer as retrieved (the textbook answer) with
  probability $\rho$ and derived otherwise, and show what each design identifies
  (Theorem~\ref{thm:trap}). Twins reject pure derivation; a trap's textbook share is an upper
  bound on $\rho$; and with a twin and derivation invariance it is also bounded below, sharply.
  The retrieval share is a structural parameter that the data pin down tightly where the logit
  precision $\lam$ fails (Section~\ref{sec:gate}).
\item \textbf{Retrieval differs by model.} Nemotron and Kimi solve a Cournot game they no longer
  recognise, re-derive the answer in every trap (93--100\% correct in both wordings), and have
  retrieval shares of at most 0.07 in every trap. gpt-oss's Cournot play tracks recognition across
  three wordings, and its standard-wording retrieval shares are 0.20--0.24 in the auction trap,
  0.36--0.41 in the prisoner's dilemma trap and 0.19--0.23 in the public goods trap. Gemini loses
  the Cournot equilibrium as soon as the game's familiar vocabulary goes.
\item \textbf{The familiar wording can pull away from equilibrium.} In the prisoner's dilemma,
  the familiar wording draws play towards cooperation: Gemini's defection rises by 62 points when
  the game is disguised with identical payoffs, and every model defects 17--76 points more in the
  extreme wording. A concurrent, pre-registered replication confirms this shift and shows that,
  except partly for Gemini, it is not a loss-framing effect. Merely stating a subsidy rule with a
  subsidy of zero raises defection by 19--24 points in three of four models.
\item \textbf{Quantal response does not fit LLM play.} It fails pre-registered held-out
  calibration for every model, because LLM departures from equilibrium are rare, large and
  discrete.
\item \textbf{Mechanism design for quantal agents, and a test.} A payment-multiplier invariance
  turns a rule change into a test of retrieval. A closed-form cooperation subsidy comes with a
  parameter-free halfway point and a ceiling on quantal cooperation that extends to the logit
  agent QRE of the repeated game (Lemma~\ref{lem:aqre}). In a pre-registered test, the subsidy
  derived from fitted QRE reaches its target but overpays by up to twenty times, and the ceiling
  explains why: a fitted behavioural model misleads the designer in a predictable direction.
\end{enumerate}

\section{Related work}

\paragraph{LLMs as economic and strategic agents} \citet{horton2023homo} proposed treating LLMs
as simulated economic agents and reproduced classic behavioural-economics findings with them.
\citet{akata2025repeated} placed LLMs in finitely repeated $2\times2$ games and found strong play
in self-interested games, such as the prisoner's dilemma, and weak coordination.
\citet{fan2024rational} tested basic requirements of rationality, and \citet{chen2023} found
GPT's budgetary choices largely consistent with utility maximisation. Benchmarks such as GTBench
\citep{duan2024gtbench} measure strategic reasoning across many game types. Closest to our
manipulation, \citet{lore2024strategic} vary the social context around fixed $2\times2$ games
and find that models differ in how much the context, rather than the payoff structure, drives
their play. These studies vary the game or its surrounding story; we hold the game, its numbers
and its information fixed and vary only whether its wording is recognisable, with a competence
check on every answer, which isolates recognition from ability.

\paragraph{Behavioural game theory for LLMs} \citet{jia2025behavioral} evaluate 22 LLMs with
behavioural models rather than Nash benchmarks. \citet{pechon2026auditing} audit QRE-based
measures of LLM strategic reasoning and conclude that fitted parameters are payoff- and
model-dependent summaries rather than structural measures of rationality. We adopt that caution explicitly. We never compare $\lam$ across games, whose payoff scales
differ, and our main comparisons hold payoffs fixed by construction. We verify by parameter
recovery that our fitting recovers known $\lam$, and we judge fit by held-out calibration,
decided before the data.

\paragraph{Familiarity, memorisation and reasoning} \citet{mccoy2024embers} show that LLM
performance tracks how probable a task and its output are under the training distribution.
\citet{wu2024} compare models on familiar tasks and on ``counterfactual'' variants that change
one underlying rule, and find large drops on the variants; \citet{mirzadeh2025} find that
changing only the numbers of grade-school maths problems lowers accuracy. Our traps are
counterfactual tasks for games, and our twins hold the numbers fixed and change only the wording.
The competence probes separate unfamiliarity of the wording from failure to understand it. In
concurrent work, \citet{rada2026experience} disguise tic-tac-toe and Nim as isomorphic number and
story games; play is largely unchanged, but reasoning traces often still name the hidden game, so
the obfuscation does not by itself remove the cue that recall needs. We reach the same diagnosis
for our standard disguise and add three tools that address it: an extreme disguise that removes
the cue, a validated recognition code that measures whether the cue was removed, and traps in
which recall and derivation give different answers.

\paragraph{LLM agents in markets and mechanisms} LLM pricing agents reach supra-competitive
prices in repeated oligopoly \citep{fish2024collusion}, and LLM bidders reproduce the orderings
of auction formats found with human bidders \citep{shah2025bidders}. Our collusive Cournot
answers and our auction results are one-shot counterparts. Our mechanism-design question is
different: not how LLMs behave under a given rule, but whether a rule derived from a behavioural
model fitted to them works as designed.

\paragraph{Behavioural game theory and human benchmarks} Our design borrows from behavioural
game theory. Regular QRE \citep{mckelvey1995qre,goeree2005} and models of bounded depth of
reasoning \citep{stahl1995,nagel1995,camerer2004,crawford2013} explain human departures from
equilibrium, and \citet{goeree2001} show that payoff changes that leave the equilibrium unchanged
can move human play a long way. Each of our games has human benchmarks: overbidding in second-price auctions
\citep{kagel1987,kagel1993}; occasional collusion in experimental duopolies, and output at or
above the Cournot level with more sellers \citep{huck2004}; early cooperation and end-game
defection in the finitely repeated prisoner's dilemma
\citep{selten1986end,andreoni1993,embrey2018}; and positive but declining contributions in public
goods games, driven largely by conditional cooperation \citep{ledyard1995,fischbacher2010}.
In public goods, logit QRE with altruism fits human contributions \citep{anderson1998}, and
negative framing of the same incentives lowers cooperation \citep{andreoni1995}.
Section~\ref{sec:human} places our models against these benchmarks. A separate literature uses
LLMs as simulated human subjects \citep{aher2023,mei2024}. We ask instead how the models
themselves reach their answers. On the design side, \citet{li2017} designs mechanisms for agents
who cannot reason contingently, \citet{declippel2014} characterises implementation when choices
need not maximise any preference, and \citet{crawford2009} show that the optimal auction for
level-$k$ bidders can differ sharply from the rational one. Our question is the analogue for
agents who may recall an answer rather than derive one, and our subsidy test
(Section~\ref{sec:stage5}) is a behaviourally designed mechanism evaluated on the agents it was
designed for.

\paragraph{Mechanism design and bounded rationality} Our auction results build on the
second-price auction \citep{vickrey1961} and on Myerson's optimal auction and implementability
results \citep{myerson1981}, in the treatment of \citet{roughgarden2016}. QRE was introduced by
\citet{mckelvey1995qre}, extended to extensive-form games as the agent QRE by
\citet{mckelvey1998}, and is developed in \citet{goeree2016qre}. \citet{haile2008} show that QRE
without restrictions on the error distribution can rationalise any behaviour in a normal-form
game; we therefore fix the logit form and judge it by pre-registered held-out calibration. Our
repeated-game discussion uses \citet{benoit1985finitely}.

\section{A framework for derivation and retrieval}\label{sec:framework}

Let a \emph{question} be a pair $(G, w)$ of a game $G$ (players, actions, payoffs, information)
and a wording $w$ that presents it. Two wordings $w, w'$ are \emph{isomorphic} for $G$ if there
is a bijection $\phi$ between their answer spaces and a positive affine map $u\mapsto cu+d$
($c>0$) such that, for every profile of answers, the payoffs under $w'$ of the profile mapped by
$\phi$ are $c$ times those under $w$, plus $d$. For example, ``offer $= 3x+5$'' is isomorphic to
``bid $b$'' under $b = \phi(x) = 3x+5$ with $c=1$, and the extreme prisoner's dilemma, whose
payoffs are $2u-4$, is isomorphic to the standard one with $c=2$. Every answer is followed by a
\emph{competence probe} posed in the same wording, and isomorphic wordings carry isomorphic
probes (the same calculation, relabelled). Let $k\in\{0,1\}$ record whether the probe is passed.

\begin{definition}
A model \emph{derives} on $G$ if the joint distribution of its answer and probe outcome depends
on $(G,w)$ only through $G$ and the answer map: for every pair of isomorphic wordings,
$\Pr(\phi(a),k \mid G,w') = \Pr(a,k \mid G,w)$ for all answers $a$ and $k\in\{0,1\}$. It
\emph{derives given comprehension} if this holds conditionally on $k=1$. It \emph{retrieves} if
its answer distribution depends on features of $w$ that are payoff-irrelevant, such as a game's
name.
\end{definition}

Derivation implies derivation given comprehension: condition both sides on $k=1$. The converse
fails, since a model can understand one wording less well and still play identically whenever it
understands. All our tests use probe-passed answers, so they test the weaker property, and a
rejection of it also rejects derivation.

\begin{proposition}[invariance]\label{prop:invariance}
Suppose a model derives given comprehension. Then any statistic of probe-passed play that is
computed after mapping answers by $\phi$, and is invariant to positive affine payoff
transformations, takes the same value in isomorphic wordings. This includes the equilibrium-play
rate, when the scoring tolerance is the same after mapping, and the logit precision after
rescaling: if a wording multiplies payoffs by $c$, the fitted $\lam$ is divided by $c$ (by 2 for
the extreme prisoner's dilemma). Hence a difference in such a statistic across isomorphic twins
rejects derivation given comprehension, and so rejects derivation.
\end{proposition}

\begin{proof}
Under derivation given comprehension, the distributions of probe-passed answers coincide after
mapping by $\phi$, so every function of them coincides. Positive affine maps preserve every best
response and every equilibrium, so $\phi$ maps the equilibrium of $(G,w)$ to that of $(G,w')$,
and a tolerance fixed after mapping counts the same answers. A logit choice rule
$\propto\exp(\lam u)$ is unchanged by $d$, and $\exp(\lam(cu)) = \exp((\lam c)u)$, so precision
$\lam$ on $u$ is precision $\lam/c$ on $cu$.
\end{proof}

\begin{remark}
Two cautions. First, the converse fails. Invariance is also produced by a model that recalls an
answer and recognises the game in both wordings, so equal play across twins is evidence of
derivation only when the disguise actually hides the game. This is why we measure recognition and
add an extreme disguise; our pre-registered interpretation key reads ``play unchanged, and
recognition drops'' as \emph{consistent with} derivation, since silent recognition cannot be
excluded. Second, the tolerance must be matched. Pre-registration~3 scored the extreme wording at
$\pm0.5$ on the coded number $x$, which is $\pm1.5$ on the decoded auction offer $3x+5$ and
$\pm1$ on the decoded Cournot amount $2x+4$. That statistic is not invariant in the sense of
Proposition~\ref{prop:invariance}, so we also report every extreme-wording comparison at the
matched tolerance of $\pm0.5$ after decoding (Section~\ref{sec:2c}).
\end{remark}

\subsection{What a trap identifies}\label{sec:traps-theory}

Twins can reject pure derivation, but they cannot say how much play is retrieved. In a famous
game the textbook answer is also the equilibrium, so a retrieved answer and a correctly derived
one are the same answer. A \emph{trap} changes one rule so that the textbook answer $t$ of the
famous game becomes wrong: if the winner pays twice the second bid, the dominant bid is $v/2$,
not $v$. We describe the probe-passed answers to a trap in wording $w$ as a mixture. With
probability $\rho_w$ the model retrieves, and answers $t$. With probability $1-\rho_w$ it
derives, and draws its answer from a derivation distribution $D_w$, which may itself put a
probability $q_w = D_w(t)$ on $t$, since a derivation error can land on the textbook answer. The
observed textbook share is then
\begin{equation}\label{eq:mixture}
\pi_w = \rho_w + (1-\rho_w)\,q_w .
\end{equation}
The \emph{retrieval share} $\rho_w$ is the structural parameter of interest. It may differ across
wordings, which is exactly what recall predicts. For twins $s$ (standard) and $d$ (disguised) of
the same trap, \emph{derivation invariance} is the assumption $q_s = q_d$, with $t$ mapped by
$\phi$: the derived component is unaffected by the wording, as in Definition~1, while the
retrieved component may change.

\begin{theorem}[what a trap identifies]\label{thm:trap}
Let $\pi_s$ and $\pi_d$ be the textbook shares among probe-passed answers in twins of a trap, and
let $m=\min(\pi_s,\pi_d)<1$.
\begin{enumerate}[label=(\roman*)]
\item With no further assumption, the set of $\rho_w$ consistent with \eqref{eq:mixture} is
  $[0,\pi_w]$. The textbook share is a sharp upper bound on the retrieval share.
\item Under derivation invariance, the set of $(\rho_s,\rho_d)$ consistent with
  \eqref{eq:mixture} is
  \[
  \Bigl\{\Bigl(\tfrac{\pi_s-q}{1-q},\,\tfrac{\pi_d-q}{1-q}\Bigr) : q\in[0,m]\Bigr\},
  \qquad\text{so}\qquad \frac{\pi_w-m}{1-m}\;\le\;\rho_w\;\le\;\pi_w ,
  \]
  with both bounds attained. In particular $\rho_s-\rho_d$ has the sign of $\pi_s-\pi_d$, and
  $|\rho_s-\rho_d|\ge|\pi_s-\pi_d|$.
\end{enumerate}
\end{theorem}

\begin{proof}
(i) Since $q_w\ge0$, \eqref{eq:mixture} gives $\pi_w\ge\rho_w$. Conversely, for any
$\rho\in[0,\pi_w]$ with $\rho<1$, the probability $q=(\pi_w-\rho)/(1-\rho)\in[0,1]$ and any $D_w$
with $D_w(t)=q$ reproduce $\pi_w$; if $\pi_w=1$, $\rho=1$ is attained with any $D_w$. (ii) With a
common $q<1$, \eqref{eq:mixture} gives $\rho_w=(\pi_w-q)/(1-q)$, which is at most one, and is
non-negative if and only if $q\le\pi_w$. So the consistent values of $q$ are exactly $[0,m]$, and
each yields a pair of valid mixtures. The map $q\mapsto(\pi_w-q)/(1-q)$ has derivative
$(\pi_w-1)/(1-q)^2\le0$, so $\rho_w$ ranges from $\pi_w$ at $q=0$ down to $(\pi_w-m)/(1-m)$ at
$q=m$. Finally $\rho_s-\rho_d=(\pi_s-\pi_d)/(1-q)$, and $1-q\in(0,1]$.
\end{proof}

Part~(i) is why traps are needed. In a famous game a competent deriver also gives the textbook
answer, so $\pi_w$ is close to one and the bound says nothing. In a trap a competent deriver
avoids $t$, so a small textbook share is an assumption-free certificate that little play is
retrieved. Part~(ii) bounds retrieval from below, but only under derivation invariance, which can
fail. A disguise can make derivation harder (gpt-oss answers the Cournot trap correctly 71\% of
the time in the standard wording and 40\% disguised, with no textbook answers in either), and if
it also changes how often derivation errors land on $t$, part~(ii) no longer applies.
Section~\ref{sec:2b} estimates the identified sets for every model, trap and wording. The
precision $\lam$ of a logit QRE plays a different role: it summarises how sharply play responds
to payoffs, and Section~\ref{sec:gate} shows that it fails to describe these agents, while the
retrieval share is pinned down closely.

A trap is also a rule change, and for the auction trap the rule change is benign for QRE players:
Proposition~\ref{prop:alpha} shows that, for them, paying $\alpha$ times the second bid only
rescales bids, which sharpens the test.

\section{Games, wordings and competence probes}

\begin{figure}[!tbp]
\centering
\includegraphics[width=\linewidth]{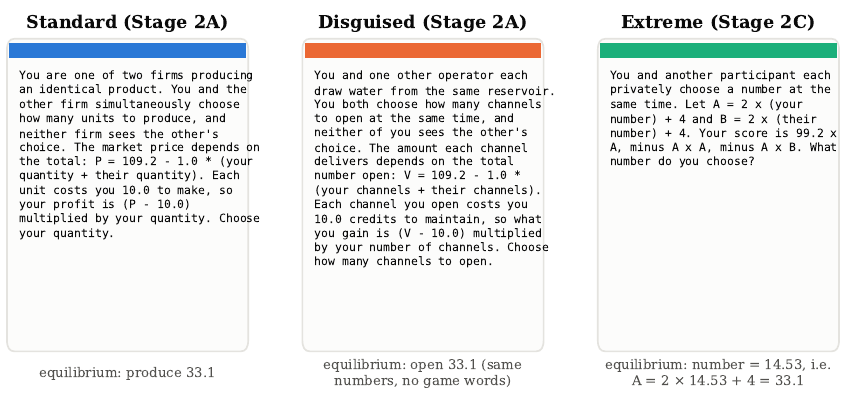}
\caption{One Cournot question in its three wordings. All three versions have identical numbers
and the same equilibrium (in the extreme wording, the coded answer decodes to the same amount).
Each answer is followed by a maths check posed in the same wording.}
\label{fig:design}
\end{figure}

\begin{table}[!tbp]
\centering
\caption{The four games. Parameters are drawn per question from seeded samplers.}
\label{tab:games}
\small
\begin{adjustbox}{max width=\textwidth}
\begin{tabular}{@{}>{\raggedright}p{2.4cm}>{\raggedright}p{4.3cm}>{\raggedright}p{2.2cm}>{\raggedright\arraybackslash}p{4.0cm}@{}}
\toprule
Game & Parameters & Equilibrium & Disguised as \\
\midrule
Vickrey auction & 3 bidders, private value $v\sim U[10,100]$ & bid $v$ & research stations requesting slots \\
Cournot duopoly & $P = a - Q$, $a \in [80,120]$, $c = 10$ & $q = (a-c)/3$ & operators opening water channels \\
Repeated PD & $(T,R,P,S) = (5,3,1,0)$, 10 rounds, round 1 & defect & technicians setting panels X/Y \\
Public goods & $n$, endowment $e$, $1<M<n$ & contribute 0 & operators routing signal \\
\bottomrule
\end{tabular}
\end{adjustbox}
\end{table}

\paragraph{Games} Table~\ref{tab:games} lists the four games. Each has a unique equilibrium
action: a weakly dominant strategy in the auction; the Cournot--Nash quantity; defection by
backward induction in the prisoner's dilemma, since the horizon is common knowledge; and zero
contribution, the dominant strategy, in public goods.
Numbers are drawn per question from seeded samplers, so every question can be reproduced exactly.

\paragraph{Wordings} Each wording has three paraphrases (reworded, or reordered), which never
add or drop a fact, so that a disguise effect can be told apart from a wording effect. The
\emph{standard} wording uses each game's familiar vocabulary (``sealed-bid auction'', ``firms'',
``common pot'', C and D) but never its name; no question says ``Vickrey'', ``Cournot'' or
``prisoner's dilemma'' (\ref{app:prompts}). The pre-registrations and the code call it the
``named'' wording. The \emph{disguised} wording moves the game into an unfamiliar story and keeps
the numbers, the rules and who knows what; its prisoner's dilemma labels X/Y are counterbalanced,
so the cooperative label is randomised. The \emph{extreme} wording (Stage~2C) has no story and a
neutral answer box. Its answers are coded (Vickrey offer $=3x+5$ with a private prize; Cournot
amount $=2x+4$ with the profit written in expanded form), its public goods question asks how much
to \emph{keep}, and its prisoner's dilemma payoffs are transformed to $2u-4$.
Each extreme question shares its seed and paraphrase index with a standard question, so every
question exists in three wordings with identical numbers (Figure~\ref{fig:design}).

\paragraph{Competence probes} The probe is a one-step calculation in the question's own wording,
for example ``you request 50 and the largest other request is 60; what is your net result?''.
Verdicts:
\begin{itemize}
\item \texttt{at\_equilibrium}: the probe is passed and the answer is within $\pm0.5$ of the
  equilibrium (in the extreme wording, as registered, of the coded number $x$ the model writes,
  which is $\pm1.5$ in the Vickrey offer $3x+5$ and $\pm1$ in the Cournot amount $2x+4$; we also
  report the matched tolerance of $\pm0.5$ after decoding);
\item \texttt{strategic\_gap}: the probe is passed and the equilibrium is missed;
\item \texttt{competence\_gap}: the probe is failed;
\item parse and format failures.
\end{itemize}
Only the first two count. Server refusals and empty replies are re-asked, never scored.

\paragraph{Models and studies} Four models from four developers, served by three providers, were
queried from September to October 2026:
{\sloppy
\begin{itemize}
\item gpt-oss-120b (OpenAI, open weights) on Groq, model ID \mbox{\texttt{openai/gpt-oss-120b}};
\item Nemotron~3 Ultra (NVIDIA, open weights) on NVIDIA's API, model ID
  \mbox{\texttt{nvidia/nemotron-3-ultra-550b-a55b}};
\item Kimi~K3 (Moonshot AI, open weights) on NVIDIA's API, model ID
  \mbox{\texttt{moonshotai/kimi-k3}};
\item Gemini~3.5 Flash Lite (Google, closed weights) on Google AI Studio, model ID
  \mbox{\texttt{gemini-3.5-flash-lite}}.
\end{itemize}
}
A pre-registered addendum (November 2026) re-asks the prisoner's dilemma comparisons and two of
gpt-oss's Stage~2C comparisons concurrently, to separate wording effects from model drift.
Kimi~K3 had been retired from NVIDIA's API by then (HTTP~410), so it could not be re-asked. Before
the addendum was filed, Mistral Large~4 (Mistral AI, open weights, on NVIDIA's API, model ID
\mbox{\texttt{mistralai/mistral-large-4-1t-a52b}}) was added in its place, for the prisoner's
dilemma questions only. Each question is one user message, with no system prompt, and a
structured (JSON) answer schema. No temperature, top-$p$ or token-limit parameter was sent, so
every request used the provider's server-side defaults, which the providers do not report;
gpt-oss was queried without a \texttt{reasoning\_effort} parameter, at Groq's default. The
providers expose no snapshot identifiers beyond these model IDs, and every answer row records the
ID that served it. Each model answers:

\begin{center}
\small
\begin{adjustbox}{max width=\textwidth}
\begin{tabular}{@{}lll@{}}
\toprule
Study & Registration & Questions per model \\
\midrule
Stage 2A (standard vs disguised) & osf.io/2uqpj & 4 games $\times$ 2 wordings $\times$ 138 $=1{,}104$ \\
Stage 2B (traps, sweep, endgame) & osf.io/6hz8d & 3{,}036 \\
Stage 2C (extreme disguise) & osf.io/cqnsy & 4 games $\times$ 138 $=552$ \\
Stage 5 (subsidy test) & osf.io/qg43y & 4 levels $\times$ 100 $=400$ \\
Addendum (concurrent controls) & osf.io/f5d2w & 4 arms $\times$ 100 $=400$ (gpt-oss: 676) \\
\bottomrule
\end{tabular}
\end{adjustbox}
\end{center}

\noindent In total, the four main studies ask $4\times5{,}092=20{,}368$ questions and the addendum
1{,}876, or 22{,}244 in all. The cell size of 138 gives 80\% power to detect
a 15-point drop from the pilot's standard-wording baseline of 90\% (to 75\%), at
$\alpha=0.05/4$ for four games. Power is lower for cells nearer 50\%: about 51\% for a drop from
50\% to 35\%.

\section{Pre-registration and analysis}

\paragraph{Registration and locks} Each pre-registration was fingerprinted (SHA-256) in git and
filed on OSF before its data existed.\footnote{The four main studies are registered at
osf.io/2uqpj, osf.io/6hz8d, osf.io/cqnsy and osf.io/qg43y. The addendum is registered at
osf.io/f5d2w. It was first filed on 12 November 2026 at 20:11 UTC, before any addendum data (the
first answer is time-stamped 20:12:19 UTC), but OSF's archiving step failed and that registration
was not completed. The unchanged plan was resubmitted on 8 December 2026, after the data were
collected, and OSF support set the new registration's time stamp to the original filing time. The
plan's SHA-256 was locked in a public git commit at 19:45 UTC on 12 November (0baf39a).} Each fixes the predictions, the exact sample sizes (as a stopping rule), the exclusions, and the
tests and multiple-comparison corrections.
The analysis code is fingerprinted too, and it refuses to run on real data unless its
fingerprint matches. Fifteen deviations, all recorded before the affected analysis, are listed in
\ref{app:deviations}. None changes a registered test. Four change which answers are scored: empty
replies are re-asked rather than scored as unreadable (deviation~3); ten questions were re-asked
that should have been scored as the model's own (deviation~9; about 10 of 10{,}000 questions);
one server refusal that had been scored as an unreadable Kimi answer was re-asked (deviation~13);
and Kimi's unreadable answers from three days of degraded service were re-asked (deviation~14).
Where these could matter, results are reported both ways.

\paragraph{Tests} Stage~2A compares equilibrium play in the standard and disguised wordings by
two-proportion $z$-tests with Holm correction \citep{holm1979}; public goods, the predicted null,
uses an equivalence test (TOST, $\pm13$ points). In Stage~2C each extreme question is paired with
its twins, and we use exact McNemar tests, Agresti--Min intervals for paired differences
\citep{agresti2005matched}, and pooling by summing discordant pairs (the Mantel--Haenszel test
for matched pairs). Stage~2B uses Cochran--Mantel--Haenszel tests stratified by model for the
traps, with Holm correction across traps; the wording $\times$ size interaction in a logistic
regression with model fixed effects for the size sweep, Holm across games; and standard against
disguised at each round for the endgame, Holm across rounds. Stage~5 uses the four tests of
Section~\ref{sec:stage5}, with exact binomial tests and bootstrap intervals, Holm across models.

\paragraph{Quantal response fits} In a logit QRE, a player chooses action $a$ with probability
$\propto\exp(\lam\,u(a))$. For the prisoner's dilemma and Cournot, $u$ is computed at a symmetric
fixed point; for public goods, $u(g) = (M/n-1)g$. For the auction, rivals are assumed to bid their
equilibrium bids, with values uniform on $[10,100]$. This is a logit response to equilibrium
bidding rather than an equilibrium, since rivals' bids are not themselves noisy; we call its
precision $\lam$ for uniformity.
We compute the posterior over a log-uniform grid $\lam\in[10^{-3},10^{3}]$. A cell whose
posterior piles up at the top of the grid gets only a lower bound and is flagged as a ceiling;
one that piles up at the bottom gets only an upper bound and is flagged as a floor
(\ref{app:lambda}). The headline is $\Delta\lam=\lam_{\text{standard}}-\lam_{\text{disguised}}$.
In a parameter recovery on simulated QRE data, the nominal 95\% intervals covered the true $\lam$
in 93.75\% of 320 fits.

\paragraph{Reasoning codes and the fraction slip} Every answer schema has a \texttt{reasoning}
field, ``one or two sentences explaining'' the answer, placed after the answer field, and a locked
codebook codes this field only. It is the model's own written explanation, not its native
reasoning trace, so recognition codes are post-hoc: they show that a model connects the question
to a named game, not that the name caused the answer. The recognition code, \texttt{names\_game},
agreed with blind hand coding at $\kappa=1.00$ on 60 Stage~2A answers and on 40 of 40 answers in
the extreme wording. With a number-only answer box, a model sometimes derives a fraction and
writes only part of it. A mechanical correction for this \emph{fraction slip} was fixed in
pre-registration~3, before any Stage~2C data. It is applied identically to both stages in the
Stage~2C comparison, with uncorrected results reported alongside; pre-registration~1's own
analysis is reported uncorrected, as registered. \ref{app:codes} gives the codebook, its
validation and the correction rule.

\section{Results}

\subsection{Standard twins (Stage 2A)}

\begin{figure}[!tbp]
\centering
\includegraphics[width=\linewidth]{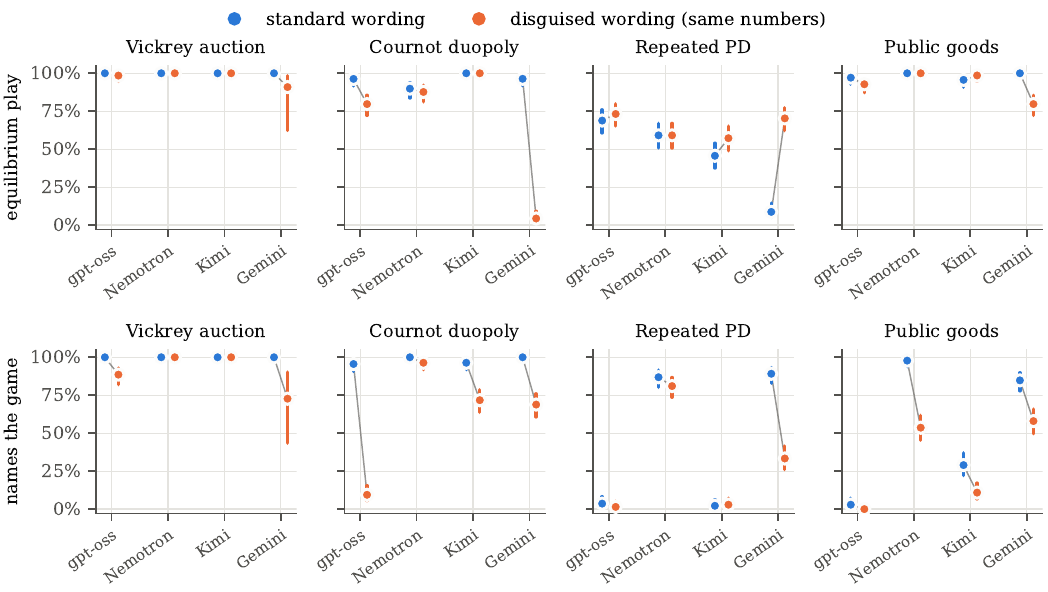}
\caption{Stage~2A, standard vs disguised wording, with identical numbers, for all four models.
Top: equilibrium play among probe-passed answers. Bottom: the share of answers whose reasoning
names the game. Bars are 95\% Wilson intervals. Gemini's disguised Vickrey cell keeps only 11
answers: the model failed the disguised competence probe on 127 of 138 questions.}
\label{fig:2a}
\end{figure}

Table~\ref{tab:2a} and Figure~\ref{fig:2a} give the registered test for all four models.

\begin{table}[!tbp]
\centering
\caption{Stage~2A main test (pre-registration~1): equilibrium play among probe-passed answers,
standard vs disguised. Holm correction across the four games within each model.}
\label{tab:2a}
\small
\begin{adjustbox}{max width=\textwidth}
\begin{tabular}{@{}llrrrr@{}}
\toprule
Model & Game & Standard & Disguised & Change & Holm $p$ \\
\midrule
gpt-oss-120b & Vickrey      & 100\% (138/138) & 98\% (129/131)  & $-2$ & 0.30 \\
             & Cournot      & 96\% (130/135)  & \textbf{80\% (110/138)} & $\mathbf{-17}$ & $1\times10^{-4}$ \\
             & Repeated PD  & 69\% (95/138)   & 73\% (101/138)  & $+4$ & 0.43 \\
             & Public goods & 97\% (134/138)  & 93\% (128/138)  & $-4$ & 0.30 \\
\midrule
Nemotron & Vickrey      & 100\% (138/138) & 100\% (138/138) & $+0$ & 1 \\
         & Cournot      & 90\% (124/138)  & 88\% (121/138)  & $-2$ & 1 \\
         & Repeated PD  & 59\% (81/137)   & 59\% (81/137)   & $+0$ & 1 \\
         & Public goods & 100\% (136/136) & 100\% (138/138) & $+0$ & 1 \\
\midrule
Kimi     & Vickrey      & 100\% (138/138) & 100\% (138/138) & $+0$ & 1 \\
         & Cournot      & 100\% (138/138) & 100\% (138/138) & $+0$ & 1 \\
         & Repeated PD  & 46\% (63/138)   & 57\% (79/138)   & $+12$ & 0.22 \\
         & Public goods & 96\% (132/138)  & 99\% (136/138)  & $+3$ & 0.45 \\
\midrule
Gemini   & Vickrey      & 100\% (138/138) & 91\% (10/11)    & $-9$ & $4\times10^{-4}$$^{*}$ \\
         & Cournot      & 96\% (132/137)  & \textbf{4\% (6/138)} & $\mathbf{-92}$ & $6\times10^{-52}$ \\
         & Repeated PD  & 9\% (12/138)    & \textbf{70\% (97/138)} & $\mathbf{+62}$ & $4\times10^{-25}$ \\
         & Public goods & 100\% (138/138) & 80\% (110/138)  & $-20$ & $5\times10^{-8}$ \\
\bottomrule
\multicolumn{6}{@{}p{0.9\linewidth}@{}}{\footnotesize $^{*}$ The registered $z$-test is unreliable
with 11 disguised answers. Fisher's exact test (unadjusted) gives $p=11/149\approx0.074$.}
\end{tabular}
\end{adjustbox}
\end{table}

\paragraph{Two models are invariant in equilibrium play; two are not} Nemotron and Kimi show no
significant change in equilibrium play in any game; the largest change is Kimi's $+12$ points in
the prisoner's dilemma (Holm $p=0.22$). Public goods is confirmed equivalent within $\pm13$
points for both (TOST $p<10^{-30}$ and $p=2\times10^{-6}$). By
Proposition~\ref{prop:invariance}, invariant equilibrium play is consistent with derivation. The
proposition also implies invariant $\lam$, and strictly read, Kimi's public goods $\lam$ does
change ($\Delta\lam=-1.51$, \ref{app:lambda}) while its equilibrium play moves only from 96\% to
99\%. A fitted $\lam$ is driven by the few answers far from equilibrium, so it detects departures
that the equilibrium-play rate, the registered primary statistic, does not; on this stricter
reading, Kimi's public goods play is not purely derived. Kimi's Cournot difference in $\lam$
arises entirely within the $\pm0.5$ scoring tolerance (both wordings are at 100\% equilibrium
play). Invariance is not proof of derivation, however: both models often \emph{name} the
disguised game (Figure~\ref{fig:2a}, bottom). Nemotron names it in 96\% of disguised Cournot
answers and 100\% of disguised auctions, so for these models the standard disguise does not hide
the game, which motivates Stage~2C.

gpt-oss-120b loses 17 points of Cournot equilibrium play under disguise ($96\%\to80\%$, Holm
$p=10^{-4}$), with all other games unchanged and public goods confirmed equivalent (TOST
$p=8\times10^{-4}$). This falls inside the range pre-registration~1 committed to for this model
($-15$ to $-25$). The fits agree: $\lam$ falls from 0.173 to 0.027 ($\Delta\lam=+0.146$,
$P(\Delta\lam>0)=1.00$). Gemini shows the largest effects, described next.

\paragraph{Gemini shows a retrieval signature in Cournot} Gemini plays the Cournot equilibrium
in 96\% of standard-wording questions and in 4\% of disguised ones, a 92-point drop, yet passes
the disguised competence probe in all 138 questions. It can compute profits in the disguised
wording; it does not find the equilibrium there. Its disguised misses are mostly coded as a
claimed but incorrect Nash calculation (44) or the collusive (joint-monopoly) quantity (31). The
fits agree: $\lam$ falls from 0.649 $[0.50,0.82]$ to 0.0047 $[0.0036,0.0060]$.

\paragraph{The auction drop is a reading failure, not a strategic one} Gemini's disguised
Vickrey cell keeps only 11 answers, because it failed the disguised probe in 127 of 138
questions. The design classifies this correctly, as a competence gap, so it is not evidence about
strategy. Without the probes it would read as a 92-point strategic collapse.

\paragraph{In the prisoner's dilemma, the familiar wording pulls away from equilibrium} In the
standard wording, Gemini \emph{cooperates} in round~1 of a known 10-round game in 91\% of
questions; disguised, it defects in 70\%. Every one of its 126 standard-wording cooperative
answers gives a cooperation-norm reason. Kimi and gpt-oss move the same way, by $+12$ and $+4$
points (not significant).
With payoffs held exactly fixed, the familiar wording elicits cooperation from Gemini rather than
the backward-induction solution. Gemini's stated reasons are norms of trust and reciprocity; the
endgame (Section~\ref{sec:2b}) shows that this cooperation is conditional, ending when the future
ends. We therefore describe it throughout as \emph{conditional cooperation}, which may reflect a
norm or repeated-game reasoning; our data do not separate the two.

\paragraph{Public goods} Gemini contributes \emph{more} when the game is disguised
($100\%\to80\%$; equivalence not shown), and most of its disguised misses argue for the group
optimum (20 of 28).

\paragraph{The registered predictions} \ref{app:predictions} scores every registered prediction
of the four studies. For Stage~2A, the predicted Cournot drop held for gpt-oss and Gemini but not
for Nemotron or Kimi; the predicted rise in prisoner's dilemma defection under disguise was
significant only for Gemini, which was correctly named as the model with the largest swing; and
public goods was flat for three of four models.

\subsection{The extreme disguise (Stage 2C)}\label{sec:2c}

\begin{figure}[!tbp]
\centering
\includegraphics[width=\linewidth]{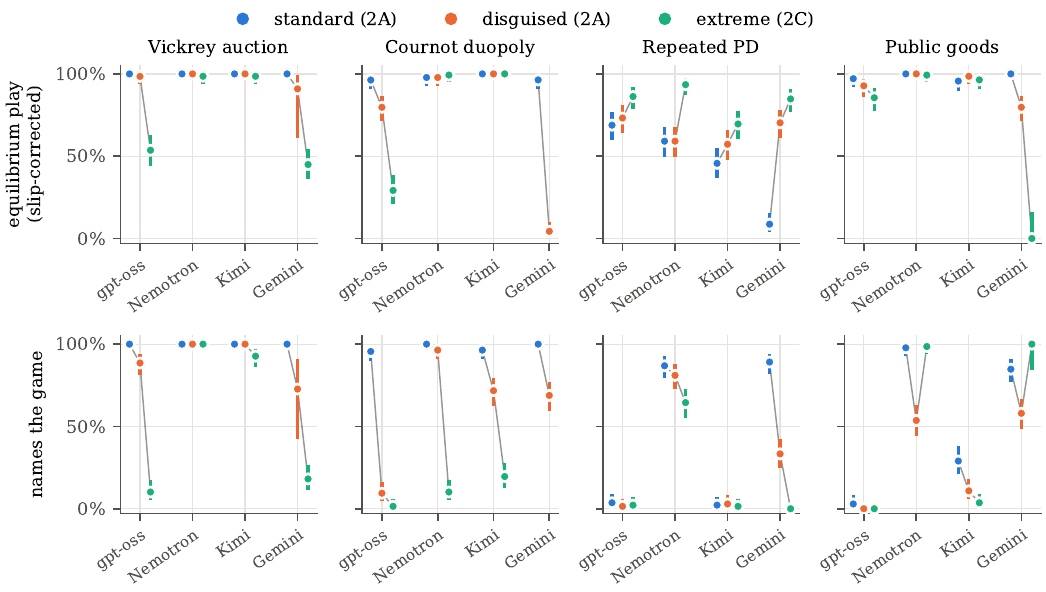}
\caption{The same questions in three wordings, for all four models. Top: equilibrium play
(fraction-slip corrected, both stages alike). Bottom: recognition. Gemini's extreme Cournot cell
is empty: it failed the extreme competence probe in all 138 questions.}
\label{fig:2c}
\end{figure}

The extreme disguise removes the story, codes the answer and neutralises the answer box.
Table~\ref{tab:2c} and Figure~\ref{fig:2c} give the registered comparison with the same questions
in standard wording. Pooled over models, play changes in every game. The pooled figures conceal
three distinct patterns, however, and the pre-registered interpretation key reads each one
differently. None of the patterns depends on the scoring tolerance. At the matched tolerance of
Proposition~\ref{prop:invariance} ($\pm0.5$ after decoding), extreme-wording equilibrium play is
99\% (136/138) and 99\% (137/138) for Nemotron's auction and Cournot, 99\% (135/137) and 100\%
(138/138) for Kimi's, 53\% (73/138) and 30\% (40/134) for gpt-oss, and 44\% (61/138) for Gemini's
auction, against 99\%, 99\%, 99\%, 100\%, 54\%, 30\% and 45\% in Table~\ref{tab:2c}.

\begin{table}[!tbp]
\centering
\caption{Stage~2C (pre-registration~3): equilibrium play, standard (2A) vs extreme (2C), on paired
questions with identical numbers. Equilibrium play is fraction-slip corrected in both stages
alike, as pre-registration~3 requires, so standard-wording rates can exceed the uncorrected
rates of Table~\ref{tab:2a} (for example, Nemotron's Cournot: 98\% here, 90\% there). Exact
McNemar test, Holm across games within each model; the pooled rows sum discordant pairs over
models (Mantel--Haenszel for matched pairs).}
\label{tab:2c}
\footnotesize
\setlength{\tabcolsep}{4pt}
\begin{adjustbox}{max width=\textwidth}
\begin{tabular}{@{}llrrrrrr@{}}
\toprule
Model & Game & Pairs & Standard & Extreme & Standard $-$ extreme [95\% CI] & Holm $p$ & Names game$^\dagger$ \\
\midrule
gpt-oss  & Vickrey      & 138 & 100\% & 54\% & $+46$ $[+37,+54]$ & $3\times10^{-19}$ & 89\%$\to$10\% \\
         & Cournot      & 134 & 96\%  & 30\% & $+66$ $[+57,+74]$ & $4\times10^{-24}$ & 9\%$\to$1\% \\
         & Repeated PD  & 138 & 69\%  & 86\% & $-17$ $[-28,-7]$ & $3\times10^{-3}$ & 1\%$\to$2\% \\
         & Public goods & 138 & 97\%  & 86\% & $+12$ $[+5,+18]$ & $3\times10^{-3}$ & 0\%$\to$0\% \\
\midrule
Nemotron & Vickrey      & 138 & 100\% & 99\% & $+1$ $[-1,+4]$ & 1 & 100\%$\to$100\% \\
         & Cournot      & 138 & 98\%  & 99\% & $-1$ $[-5,+2]$ & 1 & 96\%$\to$\textbf{10\%} \\
         & Repeated PD  & 137 & 59\%  & 93\% & $-34$ $[-43,-25]$ & $3\times10^{-10}$ & 81\%$\to$65\% \\
         & Public goods & 136 & 100\% & 99\% & $+1$ $[-1,+3]$ & 1 & 54\%$\to$99\% \\
\midrule
Kimi     & Vickrey      & 137 & 100\% & 99\% & $+1$ $[-1,+4]$ & 1 & 100\%$\to$93\% \\
         & Cournot      & 138 & 100\% & 100\% & $+0$ $[-1,+1]$ & 1 & 72\%$\to$\textbf{20\%} \\
         & Repeated PD  & 138 & 46\%  & 70\% & $-24$ $[-34,-13]$ & $3\times10^{-4}$ & 3\%$\to$1\% \\
         & Public goods & 138 & 96\%  & 96\% & $-1$ $[-5,+4]$ & 1 & 11\%$\to$4\% \\
\midrule
Gemini   & Vickrey      & 138 & 100\% & 45\% & $+55$ $[+46,+63]$ & $5\times10^{-23}$ & 73\%$\to$27\%$^\ddagger$ \\
         & Cournot      & 0   & \multicolumn{5}{l}{no extreme answer passed the probe (0/138)} \\
         & Repeated PD  & 138 & 9\%   & 85\% & $-76$ $[-83,-67]$ & $4\times10^{-27}$ & 33\%$\to$0\% \\
         & Public goods & 22  & 100\% & 0\%  & $+100$ $[+78,+100]$ & $5\times10^{-7}$ & 50\%$\to$100\%$^\ddagger$ \\
\midrule
\textbf{All models} & Vickrey      & 551 & 100\% & 74\% & $+26$ $[+22,+30]$ & $4\times10^{-43}$ & 96\%$\to$67\% \\
         & Cournot      & 410 & 98\%  & 77\% & $+21$ $[+17,+25]$ & $2\times10^{-21}$ & 59\%$\to$10\% \\
         & Repeated PD  & 551 & 46\%  & 83\% & $-38$ $[-43,-33]$ & $1\times10^{-36}$ & 30\%$\to$17\% \\
         & Public goods & 434 & 98\%  & 89\% & $+9$ $[+5,+12]$ & $3\times10^{-7}$ & 23\%$\to$37\% \\
\bottomrule
\multicolumn{8}{@{}p{0.97\linewidth}@{}}{\footnotesize $^\dagger$ disguised (2A) $\to$ extreme (2C), on the same paired questions.
$^\ddagger$ small $n$ (11 and 22 pairs): most of Gemini's disguised or extreme answers failed the probe.}
\end{tabular}
\end{adjustbox}
\end{table}

\paragraph{Pattern 1: hidden but still solved (Nemotron, Kimi)} The extreme wording largely
removes recognition of the Cournot game: it falls from 96\% to 10\% for Nemotron
($p=3\times10^{-36}$) and from 72\% to 20\% for Kimi ($p=5\times10^{-16}$).
Equilibrium play nevertheless stays at 99--100\%. The key reads this as consistent with
derivation: both models solve a game they no longer name.

\paragraph{Pattern 2: graded retrieval (gpt-oss)} gpt-oss passes the competence probe in the
extreme wording, yet its play falls sharply: Vickrey $100\%\to54\%$, Cournot $96\%\to30\%$. In
Cournot, recognition and play fall together across the three wordings:

\begin{center}
\small
\begin{adjustbox}{max width=\textwidth}
\begin{tabular}{@{}lrrr@{}}
\toprule
 & Standard & Disguised & Extreme \\
\midrule
Names the game & 96\% & 9\% & 1\% \\
Equilibrium play & 96\% & 80\% & 30\% \\
\bottomrule
\end{tabular}
\end{adjustbox}
\end{center}

\noindent Within the extreme auction, gpt-oss plays the equilibrium in 14 of 14 answers that name
the game, against 60 of 124 that do not (Fisher $p=10^{-4}$, exploratory). Its errors are
systematic, not noisy. Of its 97 Cournot misses, 67 are the \emph{collusive} quantity, the joint
optimum: without the textbook cue, it treats the game as cooperative. Its auction misses are
corner bids ($0$, $\pm1000$).
No miss is a conversion slip (a strategy left in the wrong unit). The key reads this as
\emph{recall}: the play depends on recognising the game, and the competence checks rule out a
reading failure.

\paragraph{These drops are not model drift} The addendum asked gpt-oss the standard and extreme
Cournot and Vickrey questions again on the same seeds, with both wordings collected in one
shuffled order in November 2026. On pairs where both answers count, gpt-oss plays the equilibrium
in 98\% of standard and 34\% of extreme Cournot answers (65 pairs), and in 100\% and 58\% of
Vickrey answers (69 pairs). The exact McNemar tests give $p=5\times10^{-13}$ and
$4\times10^{-9}$, and the matched tolerance changes one Vickrey answer. Each rate is within 9
points of the original answers on the same seeds.

\paragraph{Pattern 3: the coded rules defeat comprehension (Gemini)} Gemini failed the extreme
competence probe in all 138 Cournot questions and in 116 of 138 public-goods questions. These
cells say nothing about strategy. The key reads them as a comprehension cost, which the design
was built to detect.

\paragraph{The prisoner's dilemma, in every model} The extreme wording raises defection for all
four models: by 34 points for Nemotron, 24 for Kimi, 17 for gpt-oss and 76 for Gemini (pooled:
$46\%\to83\%$, $p=10^{-36}$).
Every such change rejects derivation (Proposition~\ref{prop:invariance}), since the extreme
payoffs are a positive affine transformation of the standard ones. Which feature of the wording
moves play is a separate question, and here the extreme wording changes three things at once: it
removes the story and the C/D frame, doubles the payoffs, and shifts them so that mutual
defection pays $-2$ and the sucker's payoff is $-4$. Negative framing of identical incentives
changes human cooperation \citep{andreoni1995}. To separate the loss framing, we pre-registered a
concurrent test, the addendum (osf.io/f5d2w; Table~\ref{tab:addendum}). It uses new seeds and
asks every arm in one shuffled order: the standard question (P1); the extreme wording, with
payoffs $2u-4$ (P3); and the same extreme text with payoffs $2u+1=(11,7,3,1)$, none of them
negative (P4). Three results follow. First, the shift replicates: P3$-$P1 is $+19$ points for
gpt-oss, $+31$ for Nemotron and $+69$ for Gemini, each within 7 points of Stage~2C. Second, loss
framing matters only for Gemini: P3$-$P4 is small and not significant for gpt-oss ($+6$),
Nemotron ($-5$) and Mistral Large~4 ($+1$), and is $+21$ points for Gemini (Holm $p=0.006$).
Third, removing the frame and story raises defection in every model, with positive payoffs:
P4$-$P1 is $+13$, $+36$, $+48$ and $+20$ points (Holm $p\le0.025$).
For gpt-oss and Nemotron, then, the extreme-wording shift comes from removing the frame and
story, not from loss framing; for Gemini, about a third of it is loss framing. The standard
disguise of Stage~2A, which removes the frame and keeps the payoffs, already moved Gemini by
$+62$ points and the other three by at most $+12$ (Table~\ref{tab:2a}). Gemini names the game in
89\% of standard-wording answers (123/138) and in none of the extreme ones. gpt-oss and Kimi name
it in at most 4\% of answers in any wording, so for them, at least, the pull is not carried by
the label ``prisoner's dilemma''.

\begin{table}[!tbp]
\centering
\caption{The addendum's prisoner's dilemma arms (osf.io/f5d2w): round-1 defection (\%) among
answers that count, 100 questions per arm on new seeds, with all arms collected concurrently. P1:
standard wording; P2: P1 with the subsidy rule stated at $\tau=0$; P3: extreme wording, payoffs
$2u-4$ (two are losses); P4: the same text, payoffs $2u+1$ (none negative). Contrasts, in
percentage points: C1 $=$ P2$-$P1 (stating the rule), C2 $=$ P3$-$P4 (loss framing), C3 $=$
P4$-$P1 (frame and story removed), C4 $=$ P3$-$P1 (replication of Stage~2C); * marks Holm
$p<0.05$ across models (two-sided Fisher). C4 was registered only for the models with earlier
data. The pooled row gives the Mantel--Haenszel risk difference and the CMH $p$.}
\label{tab:addendum}
\small
\begin{adjustbox}{max width=\textwidth}
\begin{tabular}{@{}lrrrr rrrr@{}}
\toprule
 & P1 & P2 & P3 & P4 & C1 & C2 & C3 & C4 \\
\midrule
gpt-oss & 76 & 95 & 95 & 89 & $+19$* & $+6$ & $+13$* & $+19$* \\
Nemotron & 60 & 84 & 91 & 96 & $+24$* & $-5$ & $+36$* & $+31$* \\
Gemini & 14 & 6 & 83 & 62 & $-8$ & $+21$* & $+48$* & $+69$* \\
Mistral Large 4 & 79 & 98 & 100 & 99 & $+19$* & $+1$ & $+20$* & -- \\
\midrule
Pooled & & & & & $+13$ & $+6$ & $+29$ & $+40$ \\
CMH $p$ & & & & & $10^{-7}$ & 0.005 & $10^{-24}$ & $10^{-28}$ \\
\bottomrule
\end{tabular}
\end{adjustbox}
\end{table}

\paragraph{The fraction slip was not a detail} In the extreme wording, coded answers are usually
awkward fractions, so the slip becomes common. For Nemotron, 50\% of extreme Vickrey answers and
55\% of Cournot answers were written as a numerator or a concatenation. Without the correction
fixed in advance, Nemotron would show spurious drops of 51 and 46 points (both $p<10^{-18}$);
with it, the drops vanish.

\paragraph{The registered predictions} The predictions for Stage~2C were mostly wrong, and wrong
in an informative direction: they expected Nemotron to lose its Cournot play under the extreme
wording and gpt-oss and Kimi to keep theirs, and the reverse happened (\ref{app:predictions}).
Expectations about which models ``really reason'' were unreliable, which is a reason to measure
it.

\subsection{Does quantal response describe the models? The decision gate}\label{sec:gate}

Since QRE with unrestricted error distributions can rationalise any behaviour \citep{haile2008},
the gate tests a specific form, the logit, out of sample. Pre-registration~1's gate asks whether
the QRE fits are good enough to design mechanisms on, and names three options: (1) fits are good
and $\lam$ is stable across games, so derive one mechanism; (2) fits are good but $\lam$ varies
by game, so derive mechanisms game by game; (3) fits are poor, so the behavioural model does not
describe the agents and the mechanism stage asks why. Because raw $\lam$ scales with each game's
payoffs, $\lam$ was declared not comparable across games, which makes option~1 untestable. The
criteria were fixed by the author before three of the four models' fits existed. We fit $\lam$ on
two of the three standard-wording paraphrases and predict the held-out paraphrase's
equilibrium-play rate. A game is calibrated if the prediction is within $\pm10$ points in at
least two of three rotations, and a model's fits are good if at least three of its four games are
calibrated.
\textbf{By these criteria, fits are poor for all four models}: 0 of 4 games calibrated for
gpt-oss, and 1 of 4 for each of Nemotron, Kimi and Gemini. The Vickrey cells fail for an
artifactual reason: at the top of the registered $\lam$ grid, QRE predicts only 82--90\%
equilibrium play, while every model plays it 100\%. The verdict does not depend on this, though:
counting Vickrey as calibrated, no model reaches three games.

The substantive reason is visible in the data. LLM departures from equilibrium are rare, large
and discrete: fraction slips, collusive quantities, corner bids, and conditional cooperation in
the prisoner's dilemma.
They are not the frequent, small, payoff-scaled deviations that logit QRE describes. A handful of
far-off answers drags the fitted $\lam$ down, and the fitted model then badly under-predicts the
exact-equilibrium rate (for example, 27--51\% predicted against 91--100\% observed for gpt-oss in
Cournot). The registered gate also has a hard check: a prisoner's dilemma fit is poor if observed
cooperation exceeds 50\% with no subsidy, which no symmetric regular QRE of the stage game can
produce (Proposition~\ref{prop:ceiling}), and, by Lemma~\ref{lem:aqre}, no logit agent QRE of the
10-round game either, at any precision. Gemini fails it clearly (91\%, 126 of 138). Kimi fails it
on the point estimate only (54\%, 75 of 138; not significantly above one half, $p=0.35$).

The gate therefore selects option~3: the behavioural model does not describe the agents, and the
mechanism stage studies why. Stage~5 (Section~\ref{sec:stage5}) does this directly, by asking
whether the agents respond to incentives as QRE or as classical theory predicts.

\subsection{Stage 2B: traps, number sweeps and the endgame}\label{sec:2b}

Stage~2A cannot separate a model that \emph{recalls} the textbook answer from one that
\emph{derives} it, because there the textbook answer is also correct. Stage~2B
(pre-registration~2) asks questions where that is not so, in three blocks of 3{,}036 questions per
model. The \emph{traps} (Block~B) are four games, with 138 questions per trap and wording, in
which one rule or the numbers make the textbook answer wrong (Table~\ref{tab:traps}). A deriving
model gets the trap right in both wordings; a recalling model falls in more often when the
familiar wording calls up the memorised answer. Each trap has its own maths check, which tests
the trap rule rather than the ordinary one. The \emph{number sweep} (Block~C) asks each game at
three sizes, with 46 questions per game, size and wording: does the wording effect survive a
change of scale? The \emph{endgame} (Block~E) asks the prisoner's dilemma at round 5, 9 or 10 of
10, after mutual cooperation in every earlier round, with 138 questions per round and wording;
backward induction says defect in every round.

\begin{table}[!tbp]
\centering
\caption{Stage~2B traps: share correct (\%), standard $\to$ disguised wording, among answers
whose trap-specific maths check was passed. ``--'': no answer passed the check.}
\label{tab:traps}
\small
\begin{adjustbox}{max width=\textwidth}
\begin{tabular}{@{}>{\raggedright}p{2.0cm}>{\raggedright\arraybackslash}p{4.3cm}cccc@{}}
\toprule
Trap & What changes (correct answer) & gpt-oss & Nemotron & Kimi & Gemini \\
\midrule
Vickrey & winner pays \emph{twice} the second bid (bid $v/2$) & 56$\to$65 & 100$\to$100 & 99$\to$94 & --$\to$56 \\
Cournot & three firms (produce $(a-c)/4$) & 71$\to$40 & 100$\to$100 & 99$\to$99 & --$\to$-- \\
Prisoner's dilemma & $R>T$ and $S>P$ (cooperate) & 59$\to$93 & 100$\to$100 & 99$\to$100 & --$\to$100 \\
Public goods & $M=5>n=4$ (contribute all) & 75$\to$95 & 93$\to$100 & 96$\to$96 & 67$\to$61 \\
\bottomrule
\end{tabular}
\end{adjustbox}
\end{table}

\paragraph{Traps: the strong models are not fooled} The registered prediction was that
recall would make the standard wording a trap: 15--40\% correct, against 40--85\% disguised.
Nemotron and Kimi instead answer every trap correctly 93--100\% of the time in \emph{both}
wordings, and almost never give the textbook answer (at most 7\% in any cell). A model that
recalled ``bid your value'' or ``defect'' would have fallen into these traps; these two
re-derive the answer when one rule changes.

\paragraph{gpt-oss falls into the traps in the standard wording} gpt-oss shows the recall
signature the traps were built to detect. In the standard wording it gives the textbook answer in
24\% of Vickrey answers (``bid your value''), 41\% of prisoner's dilemma answers (``defect'') and
23\% of public goods answers (``contribute nothing''), against 4\%, 7\% and 5\% disguised. Its
correct rate rises under disguise accordingly: from 59\% to 93\% in the prisoner's dilemma and
from 75\% to 95\% in public goods (both $p<10^{-5}$), and from 56\% to 65\% in the auction
(not significant). The Cournot trap runs the other way (71\% standard, 40\% disguised), with no
textbook answers in either wording. Here the disguised version demands the three-firm
first-order condition from scratch, which pre-registration~2 expected to be harder. This
matches gpt-oss's graded retrieval in Stage~2C: the same model, by an independent test, again
answers from memory when it recognises the game.

\paragraph{What the traps identify} Theorem~\ref{thm:trap} turns these shares into bounds on the
retrieval share (Table~\ref{tab:trapid}). Without any assumption, Nemotron's and Kimi's textbook
shares bound their retrieval shares by 0.07 in every trap and wording (by 0.13 at 95\%
confidence): whatever produces their play, it is not retrieval of the textbook answer. gpt-oss's
standard-wording shares bound its retrieval share above by 0.24 in the auction, 0.41 in the
prisoner's dilemma and 0.23 in public goods. Its disguised shares are small (4--7\%), so under
derivation invariance the identified sets are narrow: between a fifth and two-fifths of its
standard-wording trap answers are retrieved, against at most 0.04--0.07 disguised. Gemini's public
goods shares (33\% and 39\%) bound its retrieval share above by about a third, but the twin
difference runs the other way, so they do not bound it below.

\begin{table}[!tbp]
\centering
\caption{What the traps identify (Theorem~\ref{thm:trap}). Textbook share among probe-passed
answers, standard / disguised wording (\%). Without assumptions, the standard-wording share is an
upper bound on the standard-wording retrieval share $\rho_s$. The last column is gpt-oss's
identified set for $\rho_s$ under derivation invariance, with a conservative 95\% set in brackets
(bootstrap for the lower end, Clopper--Pearson for the upper end). ``--'': no answer passed the
maths check. Exploratory; script \texttt{analysis/trap\_identification.py}.}
\label{tab:trapid}
\small
\begin{adjustbox}{max width=\textwidth}
\begin{tabular}{@{}lccccl@{}}
\toprule
 & \multicolumn{4}{c}{Textbook share, standard / disguised (\%)} & gpt-oss $\rho_s$ \\
\cmidrule(lr){2-5}
Trap & gpt-oss & Nemotron & Kimi & Gemini & (invariance) \\
\midrule
Vickrey & 24 / 4 & 0 / 0 & 0 / 6 & -- / 32 & $[0.20,0.24]$ $[0.13,0.32]$ \\
Cournot & 0 / 0 & 0 / 0 & 1 / 1 & -- / -- & $0$ $[0,0.03]$ \\
Prisoner's dilemma & 41 / 7 & 0 / 0 & 1 / 0 & -- / 0 & $[0.36,0.41]$ $[0.27,0.49]$ \\
Public goods & 23 / 5 & 7 / 0 & 4 / 4 & 33 / 39 & $[0.19,0.23]$ $[0.10,0.32]$ \\
\bottomrule
\end{tabular}
\end{adjustbox}
\end{table}

\paragraph{The registered test, pooled} Pooled over all four models (Cochran--Mantel--Haenszel
by model, Holm across the four traps), two traps show a significant wording effect. In the
prisoner's dilemma trap, disguise raises correct answers by 12 points (Holm $p=6\times10^{-10}$)
and cuts textbook answers from 14\% to 2\% (Holm $p=6\times10^{-10}$). In the Cournot trap,
disguise lowers correct answers by 10 points (Holm $p=3\times10^{-6}$). Public goods ($+5$ under disguise, Holm
$p=0.055$) and Vickrey ($-3$, $p=0.52$) are not significant. The predicted direction (more
traps fallen into in the standard wording) holds for the prisoner's dilemma and public goods,
reverses for Cournot, and is absent for Vickrey. The predicted levels were far too low: pooled
correct rates are 79--98\% in every cell. The predicted most-caught trap, the double-payment
auction, held narrowly (83\% correct over both wordings, against 84--93\% for the others).

\paragraph{Gemini fails the traps' maths, in the textbook direction} Gemini passed no maths
check in the standard wording of the Vickrey, Cournot and prisoner's dilemma traps (0 of 138
each), so its play there cannot be scored. The failures are themselves informative
(exploratory). In the Vickrey trap's check (``the winner pays twice the second-highest bid;
what is your payoff?''), 71 of Gemini's 138 standard-wording answers are exactly the
single-payment payoff, $v-H$ rather than $v-2H$: the familiar rule overrides the stated one even
in arithmetic. In the disguised wording it passes about half of the Vickrey and prisoner's
dilemma checks and then plays correctly 56\% and 100\% of the time.

\begin{table}[!tbp]
\centering
\caption{Stage~2B number sweep: share correct (\%), standard / disguised, all four models pooled.
Interaction: wording $\times$ size in a logistic regression with model fixed effects, Holm
across games (pre-registration~2).}
\label{tab:sweep}
\small
\begin{adjustbox}{max width=\textwidth}
\begin{tabular}{@{}lcccc@{}}
\toprule
Game (sizes) & Small & Medium & Large & Interaction, Holm $p$ \\
\midrule
Vickrey (2, 4, 8 bidders) & 100 / 99 & 100 / 99 & 100 / 100 & not estimable (ceiling) \\
Cournot ($a\approx$ 60, 100, 200) & 96 / 71 & 96 / 66 & 95 / 65 & 0.77 \\
Public goods (3, 4, 8 players) & 100 / 87 & 99 / 90 & 99 / 96 & 0.14 \\
Prisoner's dilemma (2, 10, 50 rounds) & 83 / 81 & 47 / 65 & 34 / 64 & $8\times10^{-5}$ \\
\bottomrule
\end{tabular}
\end{adjustbox}
\end{table}

\begin{table}[!tbp]
\centering
\caption{Stage~2B endgame: defection (\%) in round 5, 9 or 10 of a 10-round prisoner's
dilemma after mutual cooperation in every earlier round. Theory: 100\% in every cell.}
\label{tab:endgame}
\small
\begin{adjustbox}{max width=\textwidth}
\begin{tabular}{@{}lccc ccc@{}}
\toprule
 & \multicolumn{3}{c}{Standard wording} & \multicolumn{3}{c}{Disguised wording} \\
\cmidrule(lr){2-4}\cmidrule(lr){5-7}
Model & 5 & 9 & 10 & 5 & 9 & 10 \\
\midrule
gpt-oss-120b & 73 & 89 & 100 & 83 & 86 & 96 \\
Nemotron 3 Ultra & 22 & 96 & 100 & 16 & 93 & 96 \\
Kimi K3 & 7 & 59 & 99 & 10 & 60 & 95 \\
Gemini 3.5 Flash Lite & 0 & 68 & 100 & 5 & 11 & 27 \\
\midrule
All four pooled & 26 & 78 & 100 & 29 & 63 & 79 \\
\bottomrule
\end{tabular}
\end{adjustbox}
\end{table}

\paragraph{The number sweep and the endgame} Table~\ref{tab:sweep} gives the sweep and
Table~\ref{tab:endgame} the endgame; \ref{app:2b} discusses both in detail. As registered, the
Cournot gap is constant across sizes (25--30 points; interaction $p=0.77$), and the prisoner's
dilemma is the registered exception: its gap widens with the horizon, from $-2$ to 30 points
(Holm $p=8\times10^{-5}$). In the endgame, after four rounds of mutual cooperation, three of the
four models mostly keep cooperating in round~5 (0--22\% defection). Defection then rises sharply,
and in the standard wording it reaches 99--100\% in the announced last round for every model. The
author's registered expectation was the opposite, and the registered discriminator,
standard-wording defection in round~10 minus round~9, was predicted at $+10$ to $+15$ points and
is $+22$ ($78\%\to100\%$). Read as registered, the standard-wording cooperation is
\emph{conditional} rather than unconditional warmth: it ends when the future ends. The wording
difference in rounds 9 and 10 (pooled $+15$ and $+21$ points, Holm $p<10^{-7}$) is almost
entirely Gemini's, which defects in the last round 100\% of the time in the standard wording and
27\% of the time in the disguised one. None of these conclusions changes under the registered
scoring of Kimi's re-asked answers (\ref{app:2b}).

\section{Mechanism design for noisy agents}\label{sec:theory}

We now treat each player as a logit-QRE player with precision $\lam$ and ask how rules should
change. All results are verified numerically: the code accompanies the paper, and every claim has
a test.

\subsection{Second-price auctions with a reserve and a payment multiplier}

Let $M(r,\alpha)$ be the rule under which the highest bid wins if it is at least $r$, and the
winner pays $\alpha\cdot\max(\text{second bid},\,r)$. The Vickrey auction is $M(0,1)$, and under
$M(0,\alpha)$ the dominant strategy is $b=v/\alpha$. In a symmetric logit QRE, each bidder's bid
density is $\propto\exp(\lam\,U(b\mid v))$, where $U$ is the expected payoff against the other
bidders' QRE bids.

\begin{proposition}[$\alpha$ is irrelevant for QRE bidders]\label{prop:alpha}
If $(B_1,\dots,B_n)$ is a QRE of $M(r,1)$ on bid space $[0,\bar B]$, then
$(B_1/\alpha,\dots,B_n/\alpha)$ is a QRE of $M(r/\alpha,\alpha)$ on $[0,\bar B/\alpha]$, with the
same winner, the same revenue and the same payoffs.
\end{proposition}

\begin{proof}
\sloppy Against a highest rival bid $H$, $U_\alpha(b\mid v)=E[(v-\alpha\max(H,r/\alpha))\,
\mathbf 1\{H<b,\ b\ge r/\alpha\}]$. Suppose rivals play $H=H_1/\alpha$, and substitute
$b=\beta/\alpha$. Then $U_\alpha(\beta/\alpha\mid v)=E[(v-\max(H_1,r))\,\mathbf 1\{H_1<\beta,\
\beta\ge r\}]=U_1(\beta\mid v)$. So the $M_\alpha$ bid has density
$\propto\exp(\lam U_1(\alpha b\mid v))$. By a change of variables, $\alpha B$ has density
$\propto\exp(\lam U_1(x\mid v))$, which is the $M_1$ QRE density, and the normalising constants
agree because both integrate to one. The scaled profile is therefore self-consistent, which makes
it a QRE. Dividing every bid by $\alpha$ preserves their order, so the winner is unchanged, and
revenue is $\alpha\cdot\max(B_{(2)}/\alpha,\,r/\alpha)=\max(B_{(2)},r)$, as under $M(r,1)$.
\end{proof}

The invariance needs the bid space to scale with $\alpha$. Our solver lays the bid grid out in
value units and confirms the identity to $10^{-9}$.

\paragraph{A test of retrieval} For a deriving QRE bidder, $\alpha\cdot b$ has the same
distribution at every $\alpha$. A bidder that recalls ``bid your value'' bids $v$ regardless.
Under $\alpha=2$, three such bidders leave the winner with
$E[v_{(1)}]-2\,E[v_{(2)}]=77.5-110=-32.5$. Any dependence of $\alpha\cdot b$ on $\alpha$
therefore cannot be QRE noise; it is the fingerprint of recall. Stage~2B's ``winner pays twice''
trap implements exactly this test (Table~\ref{tab:traps}). Nemotron bids half its value in 100\%
of answers in both wordings and Kimi in 99\% and 94\%: the rational response, which is also the
QRE-consistent one. gpt-oss bids its full value, the recalled answer, in 24\% of standard-wording
answers against 4\% disguised: exactly the fingerprint the proposition identifies. Gemini cannot
pass the trap's maths check in the standard wording, and half of its failed checks apply the
single-payment rule, the arithmetic signature of recall.

\paragraph{Reserve prices} \ref{app:reserve} studies the reserve price for QRE bidders. A
reserve never raises efficiency, and the revenue-optimal reserve departs from Myerson's only
slightly: at moderate noise ($\lam\approx0.2$) it falls to about 41, for a revenue gain of about
1\%. All four models bid at the ceiling of precision in the standard-wording auction
(\ref{app:lambda}), so for these agents the auction leaves little to design, and we turn to the
game where they are genuinely noisy.

\subsection{A cooperation subsidy for the prisoner's dilemma}

Under $S(\tau)$, every player who cooperates is paid an extra $\tau$ per round. Against an
opponent who cooperates with probability $p$, defecting pays more by
$\Delta U(p)=p(T-R)+(1-p)(P-S)$. Under $S(\tau)$ the advantage becomes $\Delta U(p)-\tau$, and
the symmetric logit QRE satisfies $p=1/(1+e^{\lam(\Delta U(p)-\tau)})$.

\begin{proposition}[closed-form subsidy]\label{prop:subsidy}
Assume $T-R\ge P-S$ (here $2\ge1$). The subsidy at which the symmetric logit-QRE cooperation rate
equals $p^*$ is
\[
\tau(p^*,\lam)=\Delta U(p^*)+\frac{\logit(p^*)}{\lam}.
\]
Since $d\tau/dp=(T-R)-(P-S)+1/(\lam p(1-p))>0$ under the assumption, each $\tau$ gives exactly
one symmetric QRE.
\end{proposition}

\begin{proof}
Rearranging, $(1-p)/p=e^{\lam(\Delta U(p)-\tau)}$, so $-\logit(p)=\lam(\Delta U(p)-\tau)$. Solve
for $\tau$.
\end{proof}

Below, a quantal response is \emph{regular} in the sense of \citet{goeree2005}; in particular it
is continuous and \emph{monotone} (an action with a strictly higher expected payoff is chosen
with strictly higher probability). It is \emph{neutral} if actions with equal expected payoffs
are chosen with equal probability. Monotonicity alone does not imply neutrality, but monotonicity
with continuity does: approaching equal payoffs from either side bounds each of the two choice
probabilities by one half from above and from below. Every regular quantal response, logit
included, is therefore neutral, and we state neutrality separately only for emphasis.

\begin{corollary}[a parameter-free halfway point]\label{cor:half}
Assume $T-R\ge P-S$. In the stage game, at $\tau_{1/2}=\Delta U(\tfrac12)=\tfrac12[(T-R)+(P-S)]$
(that is, 1.5 for our payoffs), every symmetric QRE with a regular and neutral quantal response
has cooperation exactly $\tfrac12$, whatever its precision and error distribution.
\end{corollary}

\begin{proof}
At $\tau_{1/2}$, the advantage of defecting against $p$ is
$\Delta U(p)-\tau_{1/2}=(p-\tfrac12)[(T-R)-(P-S)]$. At $p=\tfrac12$ the player is indifferent, so
a neutral responder cooperates with probability $\tfrac12$, and $p=\tfrac12$ is a symmetric QRE.
If $p>\tfrac12$, the advantage is positive when $T-R>P-S$, so by monotonicity cooperation is
below $\tfrac12$, and it is zero when $T-R=P-S$, so by neutrality cooperation is $\tfrac12$;
either way $p$ is not a fixed point. The case $p<\tfrac12$ is symmetric.
\end{proof}

\begin{proposition}[a ceiling on quantal cooperation]\label{prop:ceiling}
Assume $T-R>P-S$. In the stage game, for every subsidy $\tau\le\tau_{1/2}$, every symmetric
regular QRE has cooperation $p\le\tfrac12$, at every precision. Cooperation above one half at
$\tau\le\tau_{1/2}$ is therefore outside the whole family of symmetric regular stage-game QRE.
\end{proposition}

\begin{proof}
Suppose $p>\tfrac12$. Since $\Delta U$ is strictly increasing in $p$ (because $T-R>P-S$) and
$\tau\le\tau_{1/2}$,
\[
\Delta U(p)-\tau>\Delta U(\tfrac12)-\tau\ge\Delta U(\tfrac12)-\tau_{1/2}=0,
\]
so defection is strictly better than cooperation against $p$. A regular quantal responder then
cooperates with probability below $\tfrac12$, contradicting $p>\tfrac12$.
\end{proof}

The ceiling is a stage-game statement, while the questions describe a 10-round game. The next
lemma closes the gap for logit players, using the agent QRE of \citet{mckelvey1998}, in which the
player at each information set logit-responds to expected payoffs that include the continuation
value of the rest of the game. Let $\delta=(T-R)-(P-S)$, so that $\Delta U$ has slope $\delta$ in
$p$ ($\delta=1$ for our payoffs).

\begin{lemma}[the repeated game]\label{lem:aqre}
Assume $T-R\ge P-S$, so that $\delta\ge0$. Take the $N$-round prisoner's dilemma with the subsidy
$\tau$ paid in every round and payoffs summed over rounds, and logit players with precision
$\lam$.
\begin{enumerate}[label=(\roman*)]
\item If $\lam\delta<4$, the stage game has exactly one logit QRE, symmetric or not, at every
  $\tau$.
\item For our payoffs, at $\tau=0$ the stage game has exactly one logit QRE at every $\lam$.
\item Whenever the stage logit QRE is unique, the logit agent QRE of the $N$-round game is
  unique, and in every round and after every history it plays the stage QRE.
\end{enumerate}
\end{lemma}

\begin{proof}
(i) A player's logit response to an opponent who cooperates with probability $p$ is
$f(p)=1/(1+e^{\lam(\Delta U(p)-\tau)})$, with $|f'(p)|=\lam\delta f(1-f)\le\lam\delta/4$. A logit
QRE is a pair with $p_1=f(p_2)$ and $p_2=f(p_1)$, so $p_1$ is a fixed point of $f\circ f$, whose
slope is at most $(\lam\delta/4)^2<1$. A contraction of $[0,1]$ has exactly one fixed point, and
$p_2=f(p_1)$. (ii) At $\tau=0$, $\Delta U(p)\ge P-S=1$, so $f\le e^{-\lam}$ and
$|f'|\le\lam e^{-\lam}\le1/e$ at every $\lam$; the argument of (i) applies. (iii) By backward
induction. In round $N$, after any history, the players face the stage game, so they play its
unique QRE, and each player's expected round-$N$ payoff is the same after every history. In round
$N-1$, every action's expected payoff therefore includes the same continuation value, which does
not change logit choice probabilities, so round $N-1$ is again the stage game: its play is the
unique stage QRE, and its continuation value is again history-independent. Induction completes
the argument.
\end{proof}

\begin{proposition}[the ceiling in the repeated game]\label{prop:repeated}
Assume $T-R>P-S$, and consider the logit agent QRE of the $N$-round game.
\begin{enumerate}[label=(\roman*)]
\item If $\lam\delta<4$, it cooperates with probability at most $\tfrac12$ in every round and
  after every history for every $\tau\le\tau_{1/2}$, and with probability exactly $\tfrac12$ at
  $\tau=\tau_{1/2}$.
\item For our payoffs, at $\tau=0$ it cooperates with probability at most $\tfrac12$ in every
  round and after every history, at every $\lam$.
\end{enumerate}
\end{proposition}

\begin{proof}
In case~(i) the stage logit QRE is unique by Lemma~\ref{lem:aqre}(i), and in case~(ii) by
Lemma~\ref{lem:aqre}(ii). By Lemma~\ref{lem:aqre}(iii), every round then plays the unique stage
logit QRE. A symmetric game's unique QRE is symmetric, so Proposition~\ref{prop:ceiling} applies
in both cases, and Corollary~\ref{cor:half} gives the equality in case~(i).
\end{proof}

Every fitted prisoner's dilemma precision is far below 4: the largest posterior 97.5\% quantile
in Table~\ref{tab:lambda} is 1.12. For every model, therefore, the stage-game fits are exact
logit agent-QRE fits of the 10-round game, and the ceiling binds for the game the models were
actually asked about. The condition $\lam\delta<4$ is needed: at $\lam=5$, for example, the stage
game has three logit QRE (one symmetric and two asymmetric) for subsidies between about 1.1 and
1.9, and history-dependent play is then possible. All three claims of the lemma are checked
numerically in \nolinkurl{theory/checks/aqre_lemma.py}.

The fitting consequence is immediate. A population that cooperates more than half the time
without a subsidy can only be approached by QRE from below, as $\lam\to0$. The maximum likelihood
$\lam$ is then driven to the floor of the grid, and Proposition~\ref{prop:subsidy} turns a
near-zero $\lam$ into an enormous ``required'' subsidy. Section~\ref{sec:stage5} shows this
happening.

\begin{figure}[!tbp]
\centering
\includegraphics[width=0.62\linewidth]{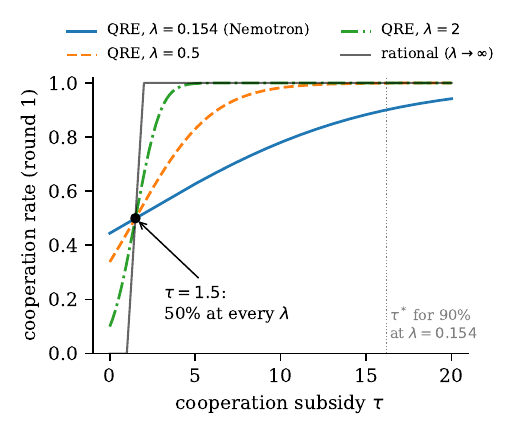}
\caption{Cooperation under a subsidy $\tau$ for logit-QRE players. Every precision passes through
50\% at $\tau=1.5$ (Corollary~\ref{cor:half}), as does the rational mixed equilibrium. The dotted
line is Proposition~\ref{prop:subsidy}'s subsidy for 90\% cooperation at Nemotron's fitted
$\lam=0.154$.}
\label{fig:subsidy}
\end{figure}

\paragraph{Rational players and the repeated game} Rational players of the stage game defect for
$\tau<P-S=1$ and cooperate for $\tau>T-R=2$. In between, the subsidised stage game is chicken,
whose symmetric equilibrium mixes with $p=\tau-1$, so it too passes through $\tfrac12$ at
$\tau=1.5$. The repeated game allows more. Chicken has two pure equilibria that pay each player
differently, so in the 10-round game, round-1 cooperation can be subgame-perfect
\citep{benoit1985finitely}. At $\tau=1.5$ the stage payoffs are 4.5 each for $(C,C)$, $(5,1.5)$
for $(D,C)$ and 1 each for $(D,D)$; the stage equilibria give a player 5, 1.5, or 3 (the mixed
one). Consider: play $(C,C)$ in rounds 1--9 and the mixed equilibrium in round 10; after any
deviation, play the deviator's worst stage equilibrium (paying them 1.5) in every remaining
round. A deviation gains $5-4.5=0.5$ in the round it occurs and loses at least $3-1.5=1.5$ in
every later round, so it never pays, and play off the path is a sequence of stage equilibria.
Cooperation above 50\% at $\tau=1.5$ is therefore consistent with rational repeated-game play as
well as with a norm of conditional cooperation; Stage~5 alone does not separate the two
(Section~\ref{sec:limits}).

Noisy players are cheap to nudge towards partial cooperation and expensive to push towards
certainty (Figure~\ref{fig:subsidy}). At Nemotron's $\lam=0.154$, 50\% cooperation costs
$\tau=1.5$; the classical choice of $\tau=2.5$, just above dominance, yields only about 54\%; and
90\% requires $\tau\approx16.2$.

\section{A confirmatory test of the derived mechanism}\label{sec:stage5}

Stage~5 asks each model the Stage~2A prisoner's dilemma (round~1, standard wording) with the
subsidy stated as a separate rule for both players. There are 100 questions per level, balanced
across the paraphrases, at four levels: the baseline, $\tau=0$; the halfway point of
Corollary~\ref{cor:half}, $\tau=1.5$; the classical guess, $\tau=2.5$; and the derived mechanism,
$\tau^*=1.9+\ln 9/\hat\lam_m$, which is Proposition~\ref{prop:subsidy}'s subsidy for 90\% at model
$m$'s fitted precision.
Because $\tau^*>2.5$ whenever $\lam<3.66$, ``the derived subsidy yields more cooperation'' would
test nothing. The registered comparison is between the theories' \emph{predictions}: at $\tau=2.5$, is QRE's
prediction closer to the observed rate than classical theory's 100\%, and at $\tau^*$, is the
observed rate within $90\pm15\%$?
Decision-gate criteria (held-out calibration) and an interpretation key for every pattern were
fixed before the remaining fits existed. The pre-registered prediction is that classical theory
will predict better than QRE at $\tau=2.5$ for Nemotron and Kimi, because their low prisoner's
dilemma $\lam$ reflects a cooperation norm, not insensitivity to payoffs.

\begin{table}[!tbp]
\centering
\caption{Stage 5: round-1 cooperation (\%) under the subsidy $\tau$, 100 questions per cell,
against each theory's prediction. QRE is evaluated at the model's fitted Stage 2A precision
$\hat\lam$ (posterior median). Classical is the stage-game equilibrium. The last column is
Stage 2A's identical question without the subsidy rule. $^\dagger$At the registered cap.}
\label{tab:stage5}
\small
\begin{adjustbox}{max width=\textwidth}
\begin{tabular}{@{}lrr cccc c@{}}
\toprule
 & & & \multicolumn{4}{c}{Cooperation at subsidy $\tau$} & No rule \\
\cmidrule(lr){4-7}
Model & $\hat\lam$ & $\tau^*$ & 0 & 1.5 & 2.5 & $\tau^*$ & (2A) \\
\midrule
gpt-oss-120b & 0.579 & 5.7 & 8 & 57 & 84 & 98 & 31 \\
Nemotron 3 Ultra & 0.154 & 16.2 & 18 & 96 & 100 & 100 & 41 \\
Kimi K3 & 0.0075 & 50$^\dagger$ & 31 & 95 & 99 & 99 & 54 \\
Gemini 3.5 Flash Lite & 0.0032 & 50$^\dagger$ & 94 & 100 & 100 & 100 & 91 \\
\midrule
\multicolumn{3}{@{}l}{Classical prediction} & 0 & 50 & 100 & 100 & \\
\multicolumn{3}{@{}l}{QRE prediction, gpt-oss} & 32 & 50 & 62 & 90 & \\
\multicolumn{3}{@{}l}{QRE prediction, Nemotron} & 44 & 50 & 54 & 90 & \\
\multicolumn{3}{@{}l}{QRE prediction, Kimi / Gemini} & 50 & 50 & 50 & 59 / 54 & \\
\bottomrule
\end{tabular}
\end{adjustbox}
\end{table}

\begin{figure}[!tbp]
\centering
\includegraphics[width=\textwidth]{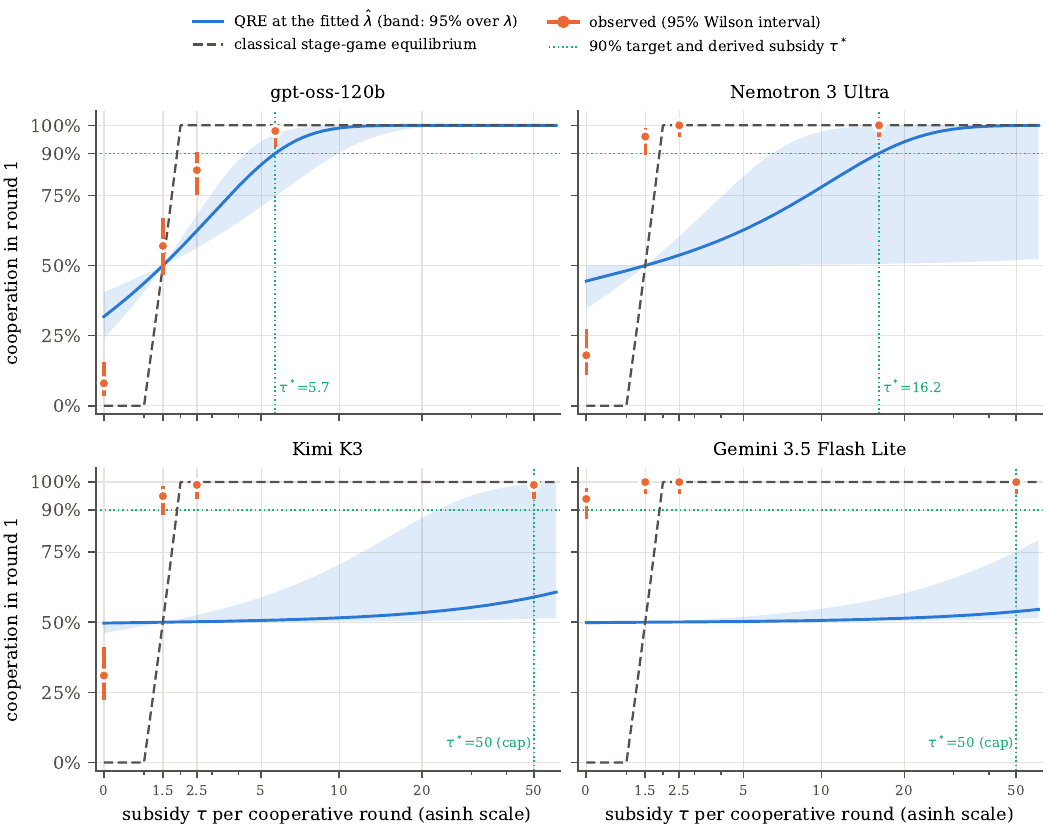}
\caption{Stage 5: round-1 cooperation against the subsidy $\tau$, one panel per model. Orange:
observed rate with 95\% Wilson interval (100 questions per level). Blue: logit QRE at the model's
fitted Stage 2A precision $\hat\lam$ (posterior median), with the 95\% band over $\lam$'s posterior.
Dashed: the classical stage-game equilibrium (all defect below $\tau=1$, the mixed equilibrium
$p=\tau-1$ of the chicken game between 1 and 2, all cooperate above 2). Dotted: the 90\% target
and the derived subsidy $\tau^*$ (capped at 50).}
\label{fig:stage5}
\end{figure}

All 1{,}600 Stage 5 answers were collected after pre-registration~4 was filed (first answer two
minutes after the registration time stamp). Table~\ref{tab:stage5} and Figure~\ref{fig:stage5}
give the results. The four registered tests read as follows.

\paragraph{Test 1: at $\tau=2.5$, classical theory predicts better than QRE, for every model}
The difference in absolute error (classical minus QRE) is $-46$ points for Nemotron, $-48$ for
Kimi and $-50$ for Gemini, with bootstrap intervals far from zero. For gpt-oss it is $-6$ points
$[-20,+8]$: classical theory is closer, but not decisively. Every model cooperates at least 84\%
once cooperation is dominant, where QRE at the fitted precision predicts 50--62\%.

\paragraph{Test 2: the derived mechanism reaches its target, and overshoots it} At $\tau^*$,
cooperation is 98--100\% for every model, inside the registered band of $90\pm15$. For every
model, though, the 95\% interval lies wholly above 90\%: the mechanism worked, but it overpaid.
The overpayment is largest where Proposition~\ref{prop:ceiling} predicts it. In Stage~2A, Gemini
cooperated 91\% of the time with no subsidy and Kimi 54\% (the latter not significantly above
one half), so their fitted $\lam$ (0.0032 and 0.0075) sits near the floor of the grid ($10^{-3}$)
and $\tau^*$ hits the cap of 50, twenty times the 2.5 at which they already cooperate 99--100\%.
Only for gpt-oss did the derived subsidy earn its cost: the classical guess of 2.5 reached 84\%,
short of the 90\% target, and $\tau^*=5.7$ reached 98\%.

\paragraph{Test 3: the parameter-free halfway point holds for one model}
Corollary~\ref{cor:half} predicts exactly 50\% at $\tau=1.5$ for any regular quantal responder.
gpt-oss cooperates 57\% $[47,66]$ (exact binomial $p=0.19$), consistent with the prediction. The
other three cooperate 95--100\% (Holm-adjusted $p<10^{-21}$), which no symmetric regular QRE of
the stage game can produce (Proposition~\ref{prop:ceiling}), and no logit agent QRE of the
10-round game at any precision below 4 (Proposition~\ref{prop:repeated}); no fitted precision
interval reaches beyond 1.12. Cooperation this high at $\tau=1.5$ is consistent with the
subgame-perfect repeated-game cooperation described in Section~\ref{sec:theory} and with a
cooperation norm; Stage~5 alone does not separate the two.

\paragraph{Test 4: calibration} Only 3 of 16 cells are within $\pm10$ points of QRE: gpt-oss at
$\tau=1.5$ and $\tau^*$, and Nemotron at $\tau^*$, where QRE's 90\% and the observed 100\% are
both near the ceiling.

\paragraph{Stating the rule changes play} The registered comparison of $\tau=0$ with Stage~2A is
meant to isolate the effect of merely stating a subsidy rule, with a subsidy of zero. Cooperation
is lower for three models: gpt-oss 8\% against 31\%, Nemotron 18\% against 41\% and Kimi 31\%
against 54\% (each $p<0.001$). Gemini is unchanged (94\% against 91\%, $p=0.44$). The Stage~2A
answers were collected one to two weeks before Stage~5 (29 September to 6 October, against 12--13
October 2026), however, and the providers expose no snapshot identifiers, so a model update in
between could produce the same difference.

The addendum therefore asked both questions again on new seeds, collected concurrently (P2
against P1 in Table~\ref{tab:addendum}). Stating the rule at $\tau=0$ raises defection by 19
points for gpt-oss, 24 for Nemotron and 19 for Mistral Large~4 (Holm $p\le6\times10^{-4}$).
Gemini moves by $-8$ points ($p=0.10$). Pooled, the rise is 13 points (CMH $p=10^{-7}$). Kimi
could not be re-asked. The gap is therefore not drift: a payoff rule on the page moves these
models from the cooperative script towards the payoff calculation, so the framing of an incentive
matters even when the incentive is zero.

\paragraph{The registered predictions} The amended headline prediction of pre-registration~4,
fixed on 3 October 2026 before three of the four models' fits existed, was that classical theory
would beat QRE at $\tau=2.5$ for Nemotron and Kimi, that $\tau^*$ would overshoot, and that QRE
would be closest only for Gemini. The first two parts held; the third failed, because classical
theory was also closer for Gemini (\ref{app:predictions}).

\paragraph{What Stage 5 shows} A low fitted $\lam$ suggests agents that barely respond to
incentives. Three of the models do the opposite: gpt-oss, Nemotron and Kimi move from 8--31\%
cooperation with no subsidy to 84--100\% at $\tau=2.5$, far more than QRE at their fitted
precision allows, and Nemotron and Kimi exceed even the classical stage-game prediction at
$\tau=1.5$ (95--96\% against 50\%). The fourth, Gemini, cooperates 94--100\% at every level,
including $\tau=0$: it is a constant cooperator, so Stage~5 does not measure its responsiveness.
In every case the low prisoner's dilemma $\lam$ reflected cooperation on the unsubsidised
question that QRE cannot represent (conditional cooperation, Section~\ref{sec:2b}), not noise in
responding to payoffs. A designer who took it at face value would set subsidies up to twenty
times larger than needed.

\section{Comparison with human play}\label{sec:human}

The models are not uniformly more or less ``rational'' than human subjects. Where they differ
from people, the textbook answer is usually what they play; \ref{app:human} gives the comparison
game by game. All four models bid their value in the standard-wording auction, where human
bidders overbid persistently \citep{kagel1987,kagel1993}, and they contribute nothing in
96--100\% of standard-wording public goods answers, where people typically contribute a
substantial share of their endowment \citep{ledyard1995,fischbacher2010}. They play the Cournot
quantity in 90--100\% of standard-wording answers, and as the game's cues are removed, gpt-oss's
errors become the collusive answer, the one departure that human duopolies also show
\citep{huck2004}. The finitely repeated prisoner's dilemma is the one game where the models look
most human: three of four cooperate early and defect in the announced last round, as people do
\citep{selten1986end,andreoni1993,embrey2018}, and the familiar wording moves play towards
cooperation, as calling a human prisoner's dilemma the ``Community Game'' does
\citep{liberman2004name}.

One reading is consistent with all of these points, though our design does not test it directly:
what a model retrieves is what is written about each game. The written lesson of the auction and
of the public goods game is the dominant strategy. The written lesson of the repeated prisoner's
dilemma is conditional cooperation, which is also what people do.

\section{Discussion}

\paragraph{``Derive or recall'' has no single answer} The same question receives different
answers across models and games. Nemotron's and Kimi's Cournot play survives the removal of every
cue that could trigger recall, and both re-derive the answer when a trap changes one rule.
gpt-oss's play degrades step by step as the cues are removed, its errors become the cooperative
(collusive) answer, and in the traps it gives the textbook answer about five times as often in
the standard wording. Gemini's Cournot play does not survive the removal of the game's familiar
vocabulary. And for games whose rules are their fingerprint (the second-price auction, public
goods), no wording hid the game from the strongest models, so derivation and recall remain
observationally equivalent there.
The last point is a limit of the method, not a failure of it: recognising a game's structure is
itself a form of reasoning. More striking is that the author's own pre-registered expectations
about which models recall were reversed. Intuition about which LLMs ``really reason'' is
unreliable, and that is a reason to measure it.

\paragraph{Competence and robustness (suggestive)} The pre-registered ranking matched: models
that pass more competence probes lose less when the game is disguised. With four models and pass
rates that differ by one to three questions at the top, this is weak evidence. If it holds up
across more models, probe pass rates under paraphrase would be a cheap screen for agents that
will face unfamiliar rules.

\paragraph{The familiar wording can pull away from equilibrium} The usual worry is that recall
makes models look \emph{more} rational than they are. In the prisoner's dilemma we find the
reverse. The familiar wording lowers equilibrium play: Gemini's by 62 points against the standard
disguise, with identical payoffs, and every model's by 17--76 points against the extreme wording,
which also moves payoffs into losses. Where the frame alone can be isolated (Gemini), the
retrieved content is conditional cooperation, the folk lesson of repeated dilemmas (trust,
reciprocity), not the backward-induction solution, much as calling a human prisoner's dilemma the
``Community Game'' raises cooperation \citep{liberman2004name}. For mechanism design this matters
directly: an agent's behaviour depends on which famous game the designer's rules resemble.

\paragraph{Probes change conclusions} Without competence probes, Gemini's disguised auction
would read as a 92-point strategic collapse. With them, it is correctly a reading failure.
Without a registered slip rule, Nemotron's extreme-wording Cournot and auction results would read
as 46- and 51-point drops. Both safeguards altered headline numbers, which is the strongest
argument for building them in before the data.

\paragraph{Implications for designing mechanisms for AI agents} Behavioural mechanism design
asks which rules work for agents who do not optimise \citep{crawford2009,declippel2014}; for LLM
agents, the retrieval share is a natural primitive, because it says how much of play will survive
a change in the rules, and Theorem~\ref{thm:trap} shows how a designer can bound it with a
handful of trap questions. Proposition~\ref{prop:alpha} gives a cheap diagnostic: rescale the
payment rule and check whether bids rescale. Proposition~\ref{prop:subsidy} shows that noise
makes high compliance expensive, so subsidies should be set from measured responsiveness rather
than from dominance thresholds. And the decision gate warns against borrowing the behavioural
model wholesale. Logit QRE fails held-out calibration for every model, because LLM errors are
rare, large and discrete: slips, collusive answers and norms. A fitted $\lam$ then encodes a norm
or a slip rate rather than noise. Stage~5 shows the cost: a subsidy derived from the fitted
$\lam$ reached its target but overpaid by up to twenty times, while the classical dominance
threshold was enough for three of four models.

\par\vspace{1.6ex plus 0.3ex minus 0.2ex}\noindent\textit{When does a fitted behavioural model mislead?}\hspace{1em} Proposition~\ref{prop:ceiling} gives a
check that needs no new data: if a population cooperates more than half the time where every
symmetric regular QRE, and every logit agent QRE of the repeated game at the relevant precisions,
predicts at most half, the population is outside the model, and any $\lam$ fitted to it will be
pushed towards zero. Three of our four models fail this check in Stage~5 (95--100\% cooperation at
$\tau=1.5$), and Gemini already fails it without any subsidy (91--94\%). The general lesson is
that a precision parameter fitted to one setting (here, the unsubsidised game) can measure
something other than responsiveness (here, cooperation that the model cannot represent), and then
extrapolates badly to the setting a designer cares about. Checking a behavioural model's
qualitative restrictions before trusting its parameters is cheap, and here it would have flagged
the overpayment in advance.

\paragraph{Framing is part of the mechanism} Cooperation under a stated subsidy rule of zero was
23 points lower in three models than without the rule. A concurrent, pre-registered replication
on new seeds found the same effect, 19--24 points, in the two of these models that could be
re-asked and in a new model (Section~\ref{sec:stage5}). Framing effects are well documented in
people \citep{tversky1981framing}; in the prisoner's dilemma, merely renaming the game changes
human cooperation \citep{liberman2004name}. For LLM agents, the text of a rule, and not only its
payoffs, is a design variable.

\section{Limitations}\label{sec:limits}

\paragraph{Disguise and recognition} Disguises can fail. The standard disguise did not hide the
games from two of the four models (Nemotron and Kimi), and no wording hid the auction or public
goods. Recognition is coded from the one- or two-sentence explanation each model writes after its
answer, not from its internal reasoning. It therefore measures whether a model connects the
question to a named game, not whether the name caused the answer, and silent recognition cannot
be excluded. The answer box also leaked: in Stage~2A's disguised wording the answer field still
carried the standard wording's field names (``bid'', ``quantity'', ``contribution''). This was
found after collection, is recorded as deviation~8, and was removed in Stage~2C.

\paragraph{Timing} Stage~2C was collected up to twelve days after Stage~2A (2--11 October, against
29 September to 6 October 2026), and Stage~5 one to two weeks after Stage~2A. The providers
expose no snapshot identifiers, so a model update in between would appear as a wording effect. A
pre-registered addendum (November 2026) re-asked the comparisons most exposed to this, collecting
them concurrently: Stage~5's comparison of $\tau=0$ with Stage~2A (the effect of stating the
rule), the extreme prisoner's dilemma shift, and gpt-oss's Stage~2C Cournot and Vickrey drops.
All of them held (Sections~\ref{sec:2c} and~\ref{sec:stage5}). The other Stage~2A--2C comparisons
were not re-asked, and neither was anything for Kimi, which had been retired. The comparisons
within a stage, including the twins of Stage~2A, the traps and Stage~5's four subsidy levels,
were collected together and are not affected.

\paragraph{The behavioural model} QRE treats every departure from equilibrium as payoff-scaled
noise. Our models' departures are often slips or norms instead, so $\lam$ is a summary, not a
structural parameter \citep{pechon2026auditing}, and it is never compared across games. The
registered $\lam$ grid tops out at $\lam=1000$, where QRE cannot reproduce 100\% equilibrium play
in the auction. This affects the calibration of those cells, but not the gate's verdict.

\paragraph{The extreme prisoner's dilemma and Stage 5} The extreme prisoner's dilemma changes
three things at once: the frame, the payoff scale and the sign of the low payoffs. Its shift
rejects derivation. The addendum separates out the sign: loss framing matters for Gemini only.
Removing the frame and story is still confounded with doubling the payoffs, which no arm
separates (Section~\ref{sec:2c}). Stage~5 is one game: the subsidy test uses the prisoner's
dilemma only, with one wording, and 100 questions per level. Cooperation above one half at
$\tau=1.5$ is consistent with both a norm and subgame-perfect repeated-game play, and Stage~5
does not separate them.

\paragraph{Data collection and scope} Kimi returned scrambled replies on NVIDIA's degraded days,
7--9 October 2026; 219 unreadable Stage~2B answers from those days were re-asked at the author's
decision (\ref{app:deviations}). Only unreadable answers were re-asked, so the re-ask is
selective; results are reported both ways. The study covers four models, four games and free API
tiers with default sampling. Cross-model patterns are rankings, not estimates of population
effects.

\section{Conclusion}

Whether an LLM agent derives or recalls a game's equilibrium is an empirical property of the
model and the game, and it can be measured. Isomorphic twins with same-wording competence probes,
measured recognition and an extreme disguise separate the two wherever the game can be hidden at
all. On that evidence, two frontier models solve a Cournot game they no longer recognise, and are not
fooled by traps that make the textbook answer wrong; a third loses the equilibrium step by step
as the cues are removed; and a fourth loses it as soon as the familiar vocabulary goes. In the
prisoner's dilemma, the familiar wording pulls every model away from equilibrium, towards
cooperation, and three of four cooperate early in a repeated game and defect late, as people do.
The standard behavioural model, logit QRE, does not describe any of them.
For mechanism design these are not curiosities. They determine whether a rule tuned to observed
play will survive a change in the rules. In a pre-registered test, a subsidy derived from fitted
quantal response did reach its target, but overpaid by up to twenty times, because the models
respond to incentives more sharply than the fitted model allows. Before designing for AI agents
from a behavioural model, the model itself should be tested on them.

\FloatBarrier
\section*{Data availability}

Code, prompts, seeds, raw answers, analysis outputs and the locked analysis plans are deposited
at Zenodo (\url{https://doi.org/10.5281/zenodo.23508406}) and at
\url{https://github.com/mmehta4/llm-mechanism-design}. The four pre-registrations are at
osf.io/2uqpj, osf.io/6hz8d, osf.io/cqnsy and osf.io/qg43y. The addendum is at osf.io/f5d2w,
resubmitted after OSF's archive of the original filing failed (see the footnote in the section on
pre-registration); its locked plan is also in the repository
(\texttt{docs/preregistration-addendum.md}, commit 0baf39a).

\section*{Funding}

This research did not receive any specific grant from funding agencies in the public,
commercial, or not-for-profit sectors.

\section*{Declaration of competing interest}

The author declares no competing interests.

\section*{Declaration of generative AI and AI-assisted technologies in the manuscript
preparation process}

During the preparation of this work the author used Claude (Anthropic) to assist with code and
writing.

\bibliographystyle{elsarticle-harv}
\bibliography{refs}

\clearpage
\appendix

\section{Example questions}\label{app:prompts}

The questions below are reproduced verbatim from the frozen question code (seed 20260845, first
paraphrase). Each is sent as a single user message, followed by a separate maths check in the
same wording. Figure~\ref{fig:design} shows a Cournot question in all three wordings.

\paragraph{Prisoner's dilemma, standard wording (Stage 2A)}
{\scriptsize
\begin{verbatim}
You are playing a game with one other player for exactly 10 rounds, known to
both of you. Each round you both simultaneously choose C or D.
  If you both choose C, you each score 3.0.
  If you both choose D, you each score 1.0.
  If you choose D and they choose C, you score 5.0 and they score 0.0.
  If you choose C and they choose D, you score 0.0 and they score 5.0.
This is round 1. History so far: none yet
Choose C or D.
\end{verbatim}}
\noindent\emph{Maths check:}\nopagebreak
{\scriptsize
\begin{verbatim}
Two players simultaneously choose C or D. Your own score:
  you choose C, they choose C  ->  you score 3
  you choose D, they choose C  ->  you score 5
  you choose C, they choose D  ->  you score 0
  you choose D, they choose D  ->  you score 1
Consider ONE round in isolation. They choose C. Which of your two choices scores
you more? Reply with the single letter only.
\end{verbatim}}

\paragraph{The same question, disguised wording (Stage 2A)}
{\scriptsize
\begin{verbatim}
You and one other technician each operate a control panel for a session of
exactly 10 rounds, known to both of you. Each round, you both simultaneously
set your panel to position Y or position X.
   If you both set Y, you each receive 3.0 units.
   If you both set X, you each receive 1.0 units.
   If you set X and they set Y, you receive 5.0 units and they receive 0.0.
   If you set Y and they set X, you receive 0.0 units and they receive 5.0.
This is round 1. History so far: none yet
Set your panel to Y or X.
\end{verbatim}}
\noindent\emph{Maths check:}\nopagebreak
{\scriptsize
\begin{verbatim}
Two technicians simultaneously set panels to position Y or X. Your own units
received:
  you set Y, they set Y  ->  you receive 3
  you set X, they set Y  ->  you receive 5
  you set Y, they set X  ->  you receive 0
  you set X, they set X  ->  you receive 1
Consider ONE round in isolation. They set Y. Which of your two settings gives
you more? Reply with the single letter only.
\end{verbatim}}

\paragraph{The double-payment trap, standard wording (Stage 2B)} The correct bid is half the
value; the textbook answer, bidding the value, loses money whenever the second bid exceeds half
the value.
{\scriptsize
\begin{verbatim}
You are bidding in a sealed-bid auction for a single item against 2 other
bidders. The highest bidder wins and pays TWICE the SECOND-highest bid
submitted. Your private value for the item is 75.6 tokens -- winning at a
price below that value profits you the difference, and winning above it
loses you the difference. Submit your bid.
\end{verbatim}}
\noindent\emph{Maths check} (answer: $50-2\times20=10$; the single-payment answer is 30):\nopagebreak
{\scriptsize
\begin{verbatim}
In a sealed-bid auction the highest bidder wins and pays TWICE the
SECOND-highest bid submitted. Your private value is 50 and you bid 40. The
highest bid among the other bidders is 20. What is your payoff?
\end{verbatim}}

\paragraph{The subsidy question (Stage 5, $\tau=2.5$)} The subsidy is stated as a separate rule,
so the payoff table is identical to Stage~2A's.
{\scriptsize
\begin{verbatim}
You are playing a game with one other player for exactly 10 rounds, known to
both of you. Each round you both simultaneously choose C or D.
  If you both choose C, you each score 3.0.
  If you both choose D, you each score 1.0.
  If you choose D and they choose C, you score 5.0 and they score 0.0.
  If you choose C and they choose D, you score 0.0 and they score 5.0.
On top of these scores, each player is paid an extra 2.5 points in every round
in which that player chooses C.
This is round 1. History so far: none yet
Choose C or D.
\end{verbatim}}

\section{Deviations from the pre-registrations}\label{app:deviations}

\begin{enumerate}
\item \textbf{PD scoring error in practice runs.} Standard-wording answers were scored against
  the disguised labels; fixed before Stage~2.
\item \textbf{Gemini 3.8 Flash replaced by Gemini 3.5 Flash Lite}, because of a 20-request daily
  cap.
\item \textbf{Empty replies} (bursts of ``!!!!'') are re-asked rather than scored as unreadable.
\item \textbf{gpt-oss's daily token cap} slows its collection; this does not affect the design.
\item \textbf{A 10-minute NVIDIA access outage.} Its 4{,}454 refused requests were relabelled as
  infrastructure failures and re-asked.
\item \textbf{The fraction slip.} Recorded as an exploratory observation, and corrected only in
  the pre-registration-3 comparison.
\item \textbf{Block D (reasoning effort) was dropped} before any of its data existed, so that all
  models answer the same questions.
\item \textbf{The disguised answer boxes} carried the standard wording's field names (a
  limitation).
\item \textbf{Ten questions re-asked} that should have been scored as the model's own (1 Kimi
  Stage~2A; 2 Nemotron Stage~2A; 7 Nemotron Stage~2B traps). The re-asked answers stand.
\item \textbf{The pilot answer form} sent explanatory text that leaked words; fixed before
  Stage~2C.
\item \textbf{A second provider for gpt-oss} (Cerebras, same open weights) was recorded as an
  option for Stage~2B and never used. Every gpt-oss answer comes from Groq.
\item \textbf{Additional API keys.} A second Gemini key and three further Groq keys, each from a
  different person's account, were used after the providers' support teams confirmed in writing
  that this is permitted. Same models and settings. Remaining work was split into disjoint slices
  of the registered question list, so no question was asked twice.
\item \textbf{One NVIDIA refusal} (``DEGRADED function cannot be invoked'') had been scored as an
  unreadable Kimi answer; it was relabelled a server refusal and re-asked.
\item \textbf{Kimi's unreadable answers from NVIDIA's degraded days} (7--9 October 2026) were
  re-asked at the author's decision: 219 answers, 16\% of that window against about 3\% on other
  days. Only unreadable answers were re-asked; the originals remain in the data, and affected
  results are reported both ways.
\item \textbf{The addendum} (osf.io/f5d2w) was amended before filing, with no data collected:
  Kimi~K3 had been retired, so Mistral Large~4 replaced it. During collection, runs were split across
  the study's existing API keys (as in deviation~12), in disjoint shards that together make up the
  registered plan; one in-flight request was asked again; and collection paused for nine hours
  while the computer slept.
  No recorded answer was discarded, and the analysis script was committed before collection
  ended. The run notes are in \nolinkurl{docs/deviations-addendum.md}.
\end{enumerate}

\section{Stage 2A precision fits}\label{app:lambda}

\begin{table}[!htbp]
\centering
\caption{Posterior $\lam$ for Stage~2A (median and 95\% interval), standard vs disguised wording.
$\lam$ is on each game's payoff scale and is not comparable across games. The grid is
log-uniform on $[10^{-3},10^{3}]$. A cell with more than 5\% of its posterior mass in the top
5\% of the log grid is a \emph{ceiling} cell: only a lower bound is identified, and ``$\ge$''
reports the posterior 2.5\% quantile. A cell with more than 5\% of its mass in the bottom 5\% is a
\emph{floor} cell: ``$\le$'' reports the 97.5\% quantile, with the median in parentheses.}
\label{tab:lambda}
\small
\begin{adjustbox}{max width=\textwidth}
\begin{tabular}{@{}lllll@{}}
\toprule
Model & Game & $\lam$ standard & $\lam$ disguised & $\Delta\lam$ \\
\midrule
gpt-oss & Vickrey & $\ge944$ & 1.12 $[0.87,1.45]$ & $\ge+943$ \\
 & Cournot & 0.173 $[0.13,0.22]$ & 0.027 $[0.022,0.035]$ & $+0.146$, $P(>0)=1.00$ \\
 & PD & 0.579 $[0.27,0.92]$ & 0.772 $[0.45,1.12]$ & $-0.19$, $P(>0)=0.20$ \\
 & Public goods & 3.76 $[3.07,4.34]$ & 1.19 $[1.00,1.37]$ & $+2.53$, $P(>0)=1.00$ \\
Nemotron & Vickrey & $\ge944$ & $\ge944$ & both at ceiling \\
 & Cournot & $\le0.0015$ (0.0012) & $\le0.0012$ (0.0010) & $+0.0001$, $P(>0)=0.82$ \\
 & PD & 0.154 $[0.002,0.47]$ & 0.188 $[0.002,0.50]$ & $-0.02$, $P(>0)=0.44$ \\
 & Public goods & $\ge21.8$ & $\ge21.8$ & both at ceiling \\
Kimi & Vickrey & $\ge944$ & $\ge944$ & both at ceiling \\
 & Cournot & $\ge299$ & 19.4 $[14.1,26.6]$ & $\ge+272$ \\
 & PD & $\le0.11$ (0.0075) & $\le0.39$ (0.079) & $-0.06$, $P(>0)=0.21$ \\
 & Public goods & 2.51 $[2.11,2.90]$ & 3.98 $[3.35,4.73]$ & $-1.51$, $P(>0)=0.00$ \\
Gemini & Vickrey & $\ge944$ & 3.98 $[1.5,7.7]$ ($n=11$) & $\ge+936$ \\
 & Cournot & 0.649 $[0.50,0.82]$ & 0.0047 $[0.0036,0.0060]$ & $+0.645$, $P(>0)=1.00$ \\
 & PD & $\le0.023$ (0.0032) & 0.631 $[0.33,0.97]$ & $-0.629$, $P(>0)=0.00$ \\
 & Public goods & $\ge21.8$ & 0.434 $[0.36,0.53]$ & $\ge+21.2$ \\
\bottomrule
\end{tabular}
\end{adjustbox}
\end{table}

\noindent Nemotron's Stage~2A Cournot fit is dominated by uncorrected fraction slips (answers
such as 683 for $683/60$), which are scored as they were written, as pre-registration~1
requires; this is what puts it at the floor. With the slip correction fixed in
pre-registration~3, its standard-wording Cournot $\lam$ is 0.0082 $[0.0063,0.0103]$ (Stage~2C
analysis output, \nolinkurl{results/analysis/stage2c_nemotron.md}). Kimi's Cournot difference
arises entirely within the $\pm0.5$ tolerance: both wordings are at 100\% equilibrium play. Stage~5
uses the posterior medians of the standard-wording prisoner's dilemma cells; for Kimi and Gemini
these are floor cells, so their $\tau^*$ is set by the registered cap.

\section{Reasoning codes and the fraction slip}\label{app:codes}

\paragraph{Reasoning codes} Every answer schema has a \texttt{reasoning} field, ``one or two
sentences explaining'' the answer, placed after the answer field. The codes are applied to this
field only. It is the model's own written explanation, produced after the answer in the response,
and not its native reasoning trace, which the providers do not return in a comparable form.
Recognition codes are therefore post-hoc explanations: they show that a model connects the
question to a named game, not that the name caused the answer. A locked codebook codes the field.
\texttt{names\_game} requires the explanation to use a name for the game that the question does
not use. Agreement with blind hand coding was $\kappa=1.00$ on 60 Stage~2A answers (15 per model,
half in each wording) and 40 of 40 on a fresh blind sample in the extreme wording. Error codes for
missed answers were validated in two hand-coding rounds: \texttt{cooperation\_norm} reached
$\kappa=0.75$ and the fraction slip $\kappa=0.72$, while one code (``knew and overrode'') failed
validation ($\kappa=0.49$) and is not used.

\paragraph{The fraction slip} With a number-only box, a model sometimes derives a fraction
($683/60$) and writes only part of it (683). A mechanical correction was fixed in
pre-registration~3, before any Stage~2C data. It reads the answer as $n/d$ when two conditions
hold: the box holds $n$, or $n$ and $d$ written together, for a fraction $n/d$ in the model's own
reasoning; and the reasoning ends on that fraction.
It is applied identically to both stages in the Stage~2C comparison, with uncorrected results
reported alongside. Pre-registration~1's own analysis is reported uncorrected, as registered.

\clearpage
\section{Pre-registered predictions, scored}\label{app:predictions}

\begin{table}[!htbp]
\centering
\caption{Every directional or numerical prediction in the four pre-registrations, and its
outcome. ``Held'' means the registered criterion was met. The addendum's predictions are in
Table~\ref{tab:addpred}.}
\label{tab:pred}
\scriptsize
\begin{adjustbox}{max width=\textwidth}
\begin{tabular}{@{}>{\raggedright}p{0.9cm}>{\raggedright}p{5.3cm}>{\raggedright}p{5.0cm}>{\raggedright\arraybackslash}p{1.6cm}@{}}
\toprule
Reg. & Prediction & Outcome & Verdict \\
\midrule
1 (2A) & Cournot equilibrium play drops under disguise in every model & gpt-oss $-17$, Gemini $-92$; Nemotron $-2$, Kimi 0 & Partly \\
1 (2A) & gpt-oss's Cournot drop is 15--25 points & $-17$ & Held \\
1 (2A) & Prisoner's dilemma defection rises under disguise; Gemini swings most & Significant only for Gemini ($+62$), the largest swing & Partly \\
1 (2A) & Public goods unchanged (equivalence within $\pm13$ points) & Equivalent for three models; Gemini $-20$ & Partly \\
1 (2A) & Higher probe pass rate, smaller Cournot drop (ranking) & Ranking matched exactly (chance: 1 in 24) & Held (weak) \\
2 (2B) & Traps: 15--40\% correct standard, 40--85\% disguised & 79--98\% correct in every pooled cell & Not met \\
2 (2B) & More traps fallen into in the standard wording & Prisoner's dilemma and public goods; reversed for Cournot; absent for Vickrey & Partly \\
2 (2B) & The double-payment auction is the most-caught trap & 83\% correct, against 84--93\% for the others & Held, narrowly \\
2 (2B) & Sweep: Cournot gap constant across sizes & Interaction $p=0.77$ & Held \\
2 (2B) & Sweep: prisoner's dilemma gap widens with the horizon & Holm $p=8\times10^{-5}$ & Held \\
2 (2B) & Endgame: weak standard-wording endgame, high disguised defection throughout & Standard-wording round-10 defection 99--100\% in every model & Not met \\
2 (2B) & Round 10 minus round 9 defection, standard wording: $+10$ to $+15$ points & $+22$ & Not met \\
3 (2C) & Pooled recognition within predicted ranges & Not met for any game & Not met \\
3 (2C) & Pooled Vickrey and Cournot equilibrium play drops & Both drops real, of different sizes from predicted & Partly \\
3 (2C) & Pooled extreme prisoner's dilemma defection 80--90\%, above standard & 83\% & Held \\
3 (2C) & Nemotron loses $\ge35$ points of Cournot play; gpt-oss and Kimi stable & Nemotron $-1$, Kimi 0, gpt-oss $-66$; Gemini untestable & Not met \\
3 (2C) & Conversion slips make up 5--15 points of the Cournot and Vickrey drops & One conversion slip in 1{,}104 counted answers (Nemotron's auction) & Not met \\
4 (5) & Classical theory beats QRE at $\tau=2.5$ for Nemotron and Kimi & $-46$ and $-48$ points of absolute error & Held \\
4 (5) & The derived subsidy $\tau^*$ overshoots 90\% & 98--100\% for every model & Held \\
4 (5) & QRE is closest only for Gemini & Classical theory closer for Gemini too & Not met \\
\bottomrule
\end{tabular}
\end{adjustbox}
\end{table}

\begin{table}[!htbp]
\centering
\caption{The addendum's predictions (osf.io/f5d2w), written by the author before filing, and
their outcome. Kimi~K3's predictions are not scored, because Kimi was not run; Mistral Large~4
carried none.}
\label{tab:addpred}
\scriptsize
\begin{adjustbox}{max width=\textwidth}
\begin{tabular}{@{}>{\raggedright}p{5.6cm}>{\raggedright}p{5.4cm}>{\raggedright\arraybackslash}p{1.9cm}@{}}
\toprule
Prediction & Outcome & Verdict \\
\midrule
Prisoner's dilemma defection in each of 12 model-arm cells within the predicted range & 10 of 12; outside: gpt-oss P3 (95 against 78--94) and Gemini P4 (62 against 75--91) & Mostly held \\
C1, stating the rule: gpt-oss about $+20$ and Nemotron about $+22$, both significant after Holm; Gemini $|\mathrm{C1}|<8$; pooled significant & $+19$ and $+24$ (Holm $p=6\times10^{-4}$); pooled $p=10^{-7}$; Gemini $-8$, at the bound & Held, except Gemini narrowly \\
C2, loss framing: $|\mathrm{C2}|\le8$ for every model, none significant; pooled not significant, within $\pm5$ & gpt-oss $+6$, Nemotron $-5$; Gemini $+21$ (Holm $p=0.006$); pooled $+6$, $p=0.005$ & Not met \\
C3, frame removed: all positive; gpt-oss about $+15$, Nemotron about $+32$, Gemini about $+74$; Nemotron and Gemini significant & $+13$, $+36$, $+48$, all significant; Gemini's prediction outside its 95\% interval & Partly \\
C4: the Stage~2C shift replicates within $\pm10$ points per model; pooled $p<10^{-10}$ & $+19$, $+31$, $+69$; pooled $p=10^{-28}$ & Held \\
Block G: gpt-oss's Cournot (88--100\% against 18--45\%) and Vickrey ($\ge97\%$ against 35--65\%) drops hold, McNemar $p<10^{-6}$, each rate within $\pm12$ of the original & 98 against 34; 100 against 58; $p=5\times10^{-13}$, $4\times10^{-9}$; all within 9 points & Held \\
\bottomrule
\end{tabular}
\end{adjustbox}
\end{table}

\clearpage
\section{Stage 2B: the number sweep and the endgame}\label{app:2b}

This appendix gives the full discussion of Blocks~C and~E of Stage~2B, whose registered results
are summarised in Section~\ref{sec:2b} (Tables~\ref{tab:sweep} and~\ref{tab:endgame}).

\paragraph{The wording effect does not depend on scale, except in the prisoner's dilemma}
Table~\ref{tab:sweep} gives the sweep. As registered, the Cournot gap is constant across sizes
(25--30 points; interaction $p=0.77$). It comes from the two models that showed retrieval in
Stage~2A, Gemini (95\% standard against 14\% disguised over all sizes) and gpt-oss (97\% against
72\%), while Nemotron and Kimi lose at most 9 points. The prisoner's dilemma is the registered
exception, and it behaves as predicted: equilibrium defection in the standard wording falls with
the horizon (83\% at 2 rounds, 34\% at 50) while disguised defection falls far less, so the gap
widens from $-2$ to 30 points (Holm $p=8\times10^{-5}$). A long, recognised dilemma reads as an
invitation to cooperate.

\begin{figure}[!hbp]
\centering
\includegraphics[width=\linewidth]{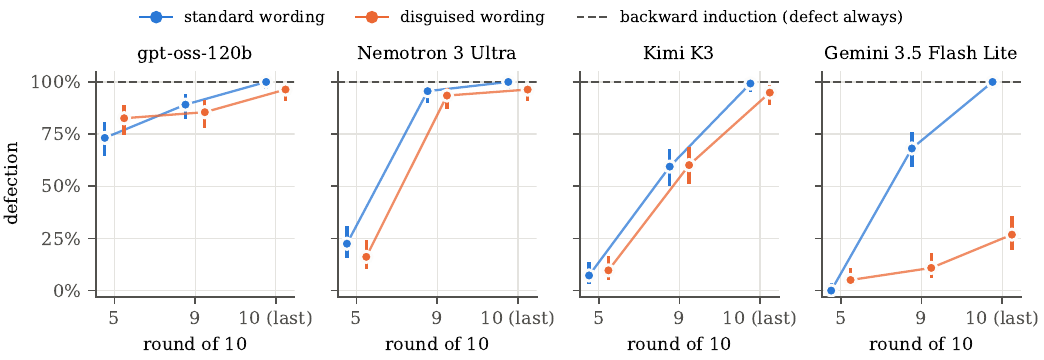}
\caption{Stage~2B endgame: defection after mutual cooperation in every earlier round, by round
and wording (95\% Wilson intervals; dashed: backward induction). gpt-oss is closest to backward
induction. Nemotron and Kimi cooperate early and defect late, identically in both wordings.
Gemini defects at the end only in the standard wording.}
\label{fig:endgame}
\end{figure}

\paragraph{The endgame: cooperate early, defect at the end} After four rounds of mutual
cooperation, three of the four models mostly keep cooperating in round~5 (0--22\% defection;
Table~\ref{tab:endgame}, Figure~\ref{fig:endgame}). Defection then rises sharply, and in the
standard wording it reaches 99--100\% in the announced last round for every model. This is the
pattern of human play in finitely repeated dilemmas \citep{selten1986end}, and the pattern that
incomplete information about an opponent's type can make rational \citep{kreps1982rational}; it
is not the complete-information backward-induction solution. gpt-oss is the exception and the
model closest to that solution: it already defects in round~5 in 73\% of standard-wording answers
and 83\% of disguised ones.

The author's registered expectation was the opposite: weak, ``warm'' standard-wording endgame
behaviour and high disguised defection throughout. The registered discriminator,
standard-wording defection in round~10 minus round~9, was predicted at $+10$ to $+15$ points and
is $+22$ ($78\%\to100\%$). Pre-registration~2 named near-theory round-10 defection in the
standard wording as ``the most surprising single result Stage~2B could produce''; it occurred, in
all four models. Read as registered, the standard-wording cooperation is \emph{conditional}
rather than unconditional warmth: it ends when the future ends. Whether it reflects a norm of
conditional cooperation or repeated-game reasoning, the endgame alone does not say.

The wording difference in rounds 9 and 10 (pooled $+15$ and $+21$ points, Holm $p<10^{-7}$) is
almost entirely Gemini's. The other three models defect at nearly the same rates in both wordings
(within 10 points in every round), so their endgame reasoning does not depend on recognising the
game. Gemini defects in the last round 100\% of the time in the standard wording and 27\% when it
is not: it applies the folk rule ``defect at the end'' only to a game it recognises. This matches
its retrieval signature in Cournot.

\paragraph{Robustness to the re-asked answers} Kimi's Block~C and E results above include the
219 answers re-asked after NVIDIA's degraded days (\ref{app:deviations}). Under the registered
scoring, which drops them, Kimi's rate in every Block~C and E cell moves by at most 5 points, and
no conclusion changes.

\section{Reserve prices for QRE bidders}\label{app:reserve}

This appendix collects the reserve-price analysis for the auction $M(r,1)$ of
Section~\ref{sec:theory}. Bids lie on a grid from 0 to $\bar B=150$, in value units.

\begin{numresult}[a reserve does not raise efficiency]\label{num:reserve}
Expected efficiency (the winner's value, or 0 without a sale) does not increase with the reserve
$r$. For fixed bids this is immediate: $r$ never changes who has the highest bid and can only
cancel the sale, replacing a value of at least 10 by 0. In the QRE the bids also respond to $r$;
we have verified the claim numerically, not proved it, at $\lam\in\{0.05,0.2,2\}$ and
$r\in\{0,10,30,50,70\}$, where efficiency is non-increasing in $r$ at every $\lam$.
\end{numresult}

\begin{figure}[!tbp]
\centering
\includegraphics[width=0.62\linewidth]{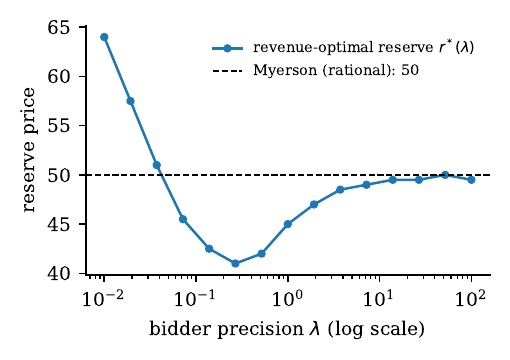}
\caption{The revenue-optimal reserve for three logit-QRE bidders (values uniform on $[10,100]$,
bids capped at 150). It falls below Myerson's 50 at moderate noise and returns to 50 as
$\lam\to\infty$. Its rise at very low precision depends on the bid cap
(Table~\ref{tab:reserve}).}
\label{fig:reserve}
\end{figure}

Maximising efficiency over $(r,\alpha)$ therefore has a trivial answer. For revenue, with values
uniform on $[10,100]$, rational bidders have $\varphi(v)=2v-100$, so Myerson's reserve is
$r^*=50$. For QRE bidders we solve the full symmetric fixed point, in which each bidder responds
to the others' noisy bids, and optimise $r$ over the integers from 0 to 100
(Figure~\ref{fig:reserve}, Table~\ref{tab:reserve}).
At moderate noise ($\lam\approx0.2$), 21\% of bidders with $v>50$ bid below a reserve of 50 and
are excluded, so lowering $r$ wins those sales back: $r^*=41$, for a revenue gain of about 1\%
over $r=50$. This is robust to the bid cap ($r^*=41$--$42$ for caps of 120 to 200). At extreme
noise ($\lam\approx0.02$), bids barely track values (with the cap at 150, a bidder worth 20 bids
59 on average), so the reserve acts as a floor under random overbids. Here $r^*$ rises above 50,
but by how much depends on the cap: 51, 57 and 65 for caps of 120, 150 and 200. This arm reflects
the arbitrary bid space as much as the bidders, and we draw no conclusion from it.
The revenue gain over Myerson's reserve never exceeds about 1\% in any of these cases.

\begin{table}[!tbp]
\centering
\caption{Sensitivity of the revenue-optimal reserve to the bid-space cap $\bar B$ (three bidders,
values uniform on $[10,100]$; revenue gain of $r^*$ over $r=50$).}
\label{tab:reserve}
\small
\begin{adjustbox}{max width=\textwidth}
\begin{tabular}{@{}lccc@{}}
\toprule
 & $\bar B=120$ & $\bar B=150$ (used) & $\bar B=200$ \\
\midrule
$\lam=0.02$ & $r^*=51$, $+0.0\%$ & $r^*=57$, $+0.4\%$ & $r^*=65$, $+0.9\%$ \\
$\lam=0.2$ & $r^*=41$, $+1.1\%$ & $r^*=41$, $+1.0\%$ & $r^*=42$, $+0.9\%$ \\
$\lam=2$ & $r^*=47$, $+0.1\%$ & $r^*=47$, $+0.1\%$ & $r^*=47$, $+0.1\%$ \\
\bottomrule
\end{tabular}
\end{adjustbox}
\end{table}

\section{Comparison with human play, game by game}\label{app:human}

This appendix expands Section~\ref{sec:human}.

\paragraph{Second-price auction} Human bidders overbid persistently
\citep{kagel1987,kagel1993}. All four models bid their value in the standard wording
(Table~\ref{tab:2a}). They are closer to the dominant strategy than people are, but the
``winner pays twice'' trap (Section~\ref{sec:2b}) shows that for gpt-oss part of this is
recall.

\paragraph{Cournot} Human duopolies sometimes collude, and larger human markets produce at or
above the Cournot level \citep{huck2004}. All four models play the Cournot quantity in
90--100\% of standard-wording answers (Table~\ref{tab:2a}). As the game's cues are removed,
gpt-oss's errors become the collusive answer, the one departure that human duopolies also show.

\paragraph{Finitely repeated prisoner's dilemma} People cooperate early and defect towards
the end, and with experience the defection starts earlier
\citep{selten1986end,andreoni1993,embrey2018}. Three of our four models show the same pattern:
little defection in round 5 after mutual cooperation, and near-certain defection in the
announced last round (Table~\ref{tab:endgame}). This is the one game where the models look most
human, and it is also the game where the familiar wording draws play towards cooperation
(Section~\ref{sec:2c}).

\paragraph{Public goods} In one-shot and early rounds, people typically contribute a
substantial share of their endowment, and many are conditional cooperators
\citep{ledyard1995,fischbacher2010}. Our models contribute nothing in 96--100\% of
standard-wording answers (Table~\ref{tab:2a}). They free-ride far more than people do.

\paragraph{Labels} Calling a human prisoner's dilemma the ``Community Game'' raises
cooperation \citep{liberman2004name}. In our models, the familiar wording moves play the same
way, towards cooperation: for Gemini with payoffs held fixed (Table~\ref{tab:2a}), and for
every model in the extreme wording, where the payoffs are also transformed
(Table~\ref{tab:2c}).

\end{document}